\documentclass[aps,prl,twocolumn,superscriptaddress,nofootinbib,longbibliography,floatfix]{revtex4-2}
\usepackage[T1]{fontenc}
\usepackage[utf8]{inputenc}
\usepackage{amsmath,amssymb,amsfonts}
\usepackage{bm}
\usepackage{dsfont}
\usepackage{graphicx}
\usepackage{placeins}
\usepackage[colorlinks=true,bookmarks=false,linkcolor=blue,citecolor=blue,urlcolor=blue]{hyperref}

\newcommand{\heff}{\hbar_{\rm eff}}
\newcommand{\Ut}{\widetilde U}
\newcommand{\Ft}{\widetilde F}
\newcommand{\Tr}{\operatorname{Tr}}

\begin{document}

\title{Quantum selection of classical attractors}

\author{Kilian Seibold}
\affiliation{Department of Physics, University of Konstanz, 78457 Konstanz, Germany}

\date{\today}

\begin{abstract}
Multistable quantum systems with identical phase-space drift and diffusion can select different stationary states, even in the semiclassical limit. 
We demonstrate this for two driven Kerr resonators, one coupled to vacuum and the other to a thermal reservoir, whose truncated Wigner equations coincide.
Their deterministic dynamics and leading local fluctuations agree, yet their stationary states, with the long-time limit taken first, concentrate on opposite attractors as the noise strength $\epsilon$ vanishes at fixed reservoir occupation. Despite its vanishing coefficient, the third-order term of the exact Wigner equation enters the escape actions at leading order and shifts the first-order dissipative phase transition. Quantum--classical correspondence is therefore hierarchical: for smooth escape branches the actions become classical for $\hbar_{\mathrm{eff}}\ll\epsilon$, with $\hbar_{\mathrm{eff}}$ the effective Planck constant, but if the switching-rate prefactor ratio also approaches its classical value, the stationary log occupation ratio generically does so only for $\hbar_{\mathrm{eff}}\ll\epsilon^{3/2}$. For $\hbar_{\mathrm{eff}}\propto\epsilon^{3/2}$ the occupations stay unequal at the drive where the truncated Wigner approximation gives equal ones.
\end{abstract}

\maketitle

\textit{Introduction}---A coherently driven nonlinear resonator can transmit light at two intensities for the same
drive~\cite{Gibbs1976}. Without noise, the initial condition decides which attractor is
reached. With noise, rare transitions between the attractors fix their stationary weights~\cite{Drummond1980}. A discontinuous change of the selected attractor in the weak-noise limit is a first-order
dissipative phase transition~\cite{Bartolo2016,Casteels2017,Minganti2018,Macieszczak2016}. Such transitions are
observed in microcavities~\cite{Rodriguez2017,Fink2018}, circuit QED~\cite{Fink2017,Fitzpatrick2017,Brookes2021,Sett2024,Chen2023}
and two-photon driven resonators~\cite{Beaulieu2025,Beaulieu2025a}, and switching between attractors limits bistable
readout~\cite{Siddiqi2004,Vijay2009}, Kerr-cat qubits and Ising
machines~\cite{Puri2017,Goto2016,Lescanne2020,Berdou2023,Frattini2024,Reglade2024,Margiani2025}.

\begin{figure*}[t]
\centering\includegraphics[width=\textwidth]{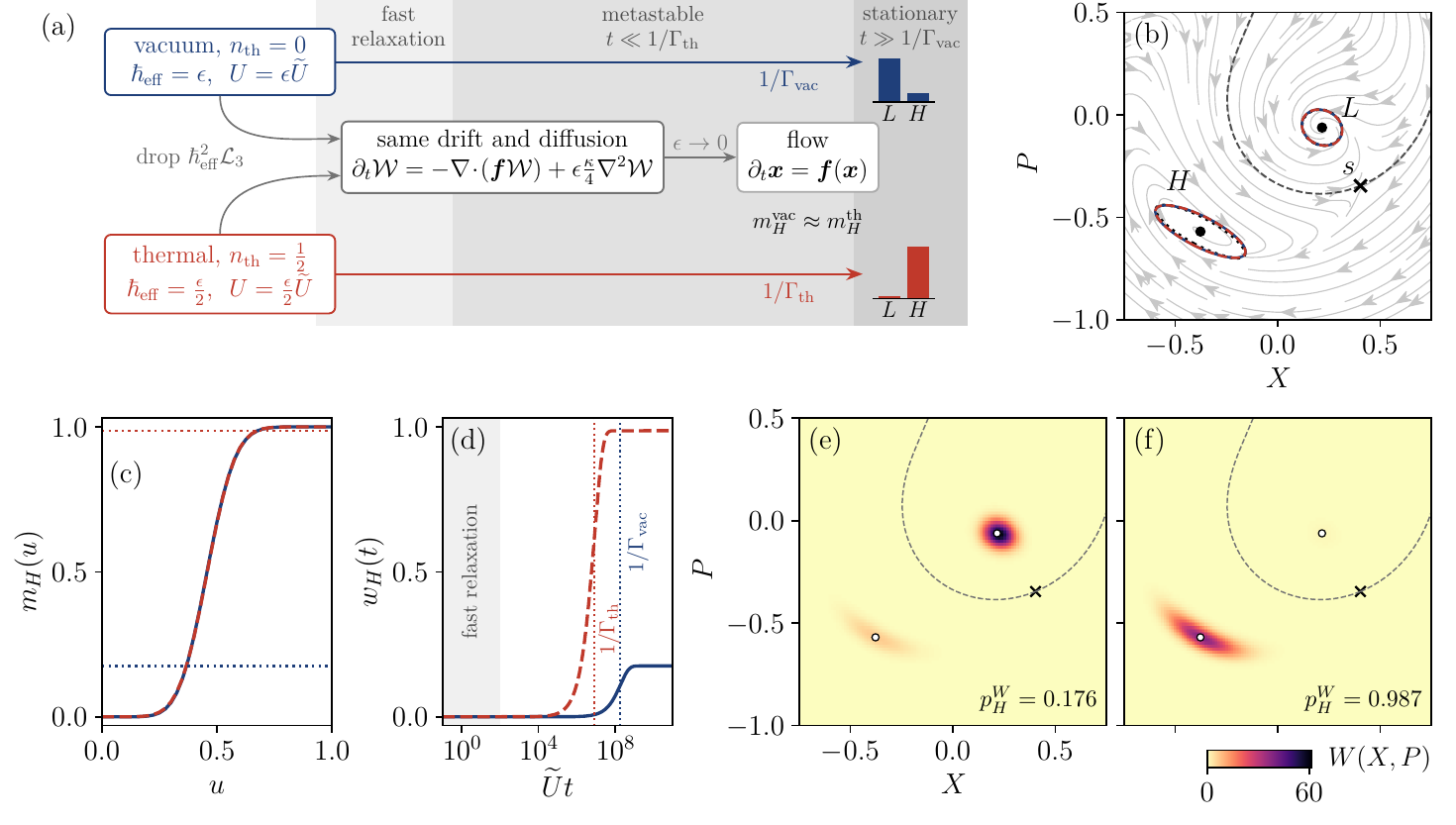}
\caption{\textit{Identical classical diffusion and matching fast relaxation, opposite stationary selection.}
Reference point, $1/\epsilon=240$. Vacuum resonator blue solid, $n_{\rm th}=1/2$ red dashed.
(a) Shading: fast relaxation; metastable regime after it, for $t\ll1/\Gamma_{\rm
th}$; stationary state for $t\gg1/\Gamma_{\rm vac}$, with bars giving $p_L$ and $p_H$.
(b) Flow with stable fixed points $L$, $H$ (dots), saddle $s$ (cross) and basin boundary (gray dashed). Ellipses:
two-standard-deviation covariances of the metastable Wigner functions and of linear noise
[Eq.~\eqref{eq:lyapunov}, black dotted].
(c) Weight $m_H(u)$ of $H$ after fast relaxation from a state prepared at $\bm x(u)$ with Wigner covariance $(\epsilon/2)\mathds{1}$. Dotted: stationary
weights $\pi_H$.
(d) Slow-mode weight $w_H(t)$ after preparation at $L$. Gray: fast relaxation. Dotted: $1/\Gamma_{\rm th}$ and $1/\Gamma_{\rm vac}$.
(e,f) Stationary Wigner functions and Wigner weight $p_H^W$ of $I>I_s$.}
\label{fig:concept}
\end{figure*}

For a classical diffusion, large-deviation theory gives the leading exponential dependence of the escape rate from attractor $a$,
$k_a\asymp\exp(-S_a/\epsilon)$,
with $\epsilon$ the noise strength and $S_a$ a quasipotential
barrier~\cite{Freidlin2012,Graham1984,Graham1986,Graham1989,MaierStein1997,Hanggi1990}. As $\epsilon\to0$, the attractor
with the larger barrier is selected. Drift and diffusion thus fix both the local fluctuations and the stationary state.
The truncated Wigner approximation (TWA) reduces a driven quantum resonator to such a diffusive
model~\cite{Polkovnikov2010,Risken1996,Polkovnikov2003,Ivanov2017,Plimak2001,Drummond2017,Deuar2021}. Resonators with the same drift and diffusion therefore have the same stationary
distribution within the TWA.

Does matching drift and diffusion then fix which attractor is selected? Diffusion approximations of jump processes can
misjudge switching rates~\cite{Hanggi1984} and even the selected
state~\cite{Keizer1987,Vellela2007,Vellela2009,Zhou2011,Roberts2026,Doering2005,Assaf2017,Billings2008,Billings2010,Dykman2010},
and the third-order derivatives dropped by the TWA change the switching rates of optically
bistable~\cite{Vogel1988,Vogel1989,Vogel1990,Risken1987,Risken1988} and parametric~\cite{Drummond1989,Kinsler1991}
resonators. Quantum activation~\cite{Dykman1988,Marthaler2006,Dykman2007,Peano2014,Guo2013,Andersen2020,Mylnikov2025a}
and Keldysh instantons~\cite{Thompson2022,Thompson2023,Thompson2026,Carde2026,Su2025,Lee2025,Mylnikov2025b} describe
quantum switching beyond diffusion, and classical stochastic instantons approximate dissipative phase
boundaries~\cite{Sepulcre2026}.

We construct two quantum resonators with identical drift and diffusion in their truncated Wigner equations that select
opposite attractors in the semiclassical limit. In the diffusion term, the noise strength $\epsilon=\heff(1+2n_{\rm
th})$, with $\heff$ the effective Planck constant, adds vacuum and thermal noise. The third-order Moyal term scales as $\heff^2$ instead, so changing $n_{\rm th}$, $U$ and $F$ together at fixed
$\epsilon$ changes only this term. Although its coefficient vanishes in the semiclassical limit, it contributes to the
escape actions at leading order and changes the critical drive of the first-order transition, while the saddle-node
bifurcations that bound bistability (mean-field spinodals) stay fixed. For smooth escape
branches the escape actions become classical for $\heff\ll\epsilon$. If the relative rate prefactors also approach their
classical values, the logarithm of the stationary occupation ratio generically approaches its TWA value only for
$\heff\ll\epsilon^{3/2}$. On the marginal scaling $\heff\propto\epsilon^{3/2}$, the
occupations stay unequal at the drive where the TWA predicts equal ones.


\begin{figure*}[t]
\centering\includegraphics[width=\textwidth]{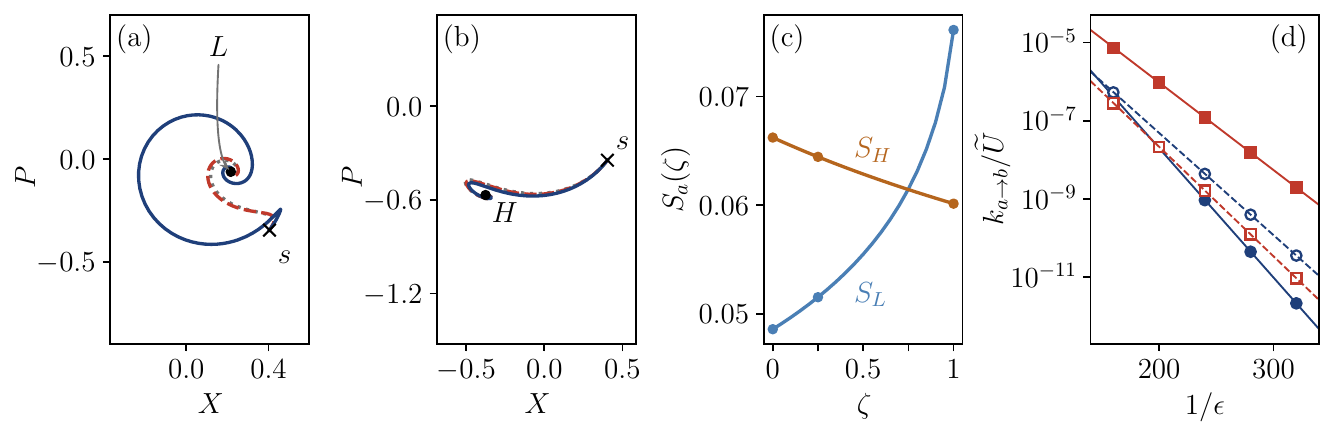}
\caption{\textit{The third-order term raises the barrier of the low-intensity attractor.}
(a) Zero-energy escape paths from $L$ to $s$ and (b) from $H$ to $s$, for $\zeta=0$ (gray dotted), $1/4$ (red
dashed) and $1$ (blue solid).
(c) Candidate escape actions $S_L(\zeta)$ and $S_H(\zeta)$ of the continued paths. Dots: paths in (a,b).
(d) Directional switching rates from the slow mode, $k_{L\to H}$ (filled) and $k_{H\to L}$ (open), for
vacuum (blue circles) and $n_{\rm th}=1/2$ (red squares). Lines: $k_{a\to b}\propto\exp[-S_a(\zeta)/\epsilon]$ with the actions of (c), anchored at $1/\epsilon=320$.}
\label{fig:escape}
\end{figure*}

\textit{Model}---We consider a bosonic mode with bare frequency $\omega_0$ and a quartic (Kerr) nonlinearity,
driven coherently at $\omega$. In the frame rotating at $\omega$ and in the rotating-wave approximation (RWA),
its effective Hamiltonian is ($\hbar=1$)~\cite{Seibold2025,Kosata2022}
\begin{equation}
 \hat H=-(\Delta-U)\hat a^\dagger\hat a+\tfrac U2\hat a^{\dagger2}\hat a^2+F(\hat a+\hat a^\dagger),
 \label{eq:H}
\end{equation}
with Kerr coefficient $U$, drive amplitude $F$ and detuning
$\Delta=(\omega^2-\omega_0^2)/2\omega$ for the mode quantized at the drive frequency~\cite{Seibold2025}. We retain only
single-photon loss and gain through a broadband Markovian reservoir with occupation $n_{\rm th}$~\cite{Gardiner1985},
which gives the Lindblad master equation
\begin{equation}
 \partial_t\hat\rho=-i[\hat H,\hat\rho]+\kappa(1+n_{\rm th})\mathcal D[\hat a]\hat\rho+\kappa n_{\rm th}\mathcal D[\hat a^\dagger]\hat\rho,
 \label{eq:master}
\end{equation}
with $\mathcal D[\hat L]\hat\rho=\hat L\hat\rho\hat L^\dagger-\{\hat L^\dagger\hat L,\hat\rho\}/2$. To tune the strength
of quantum noise at a fixed classical flow, we scale $U=\heff\Ut$ and
$F=\Ft/\sqrt\heff$~\cite{Nowoczyn2026Melting,SeiboldRotaSavona2020,Casteels2017} and use the quadratures $\hat
X=\sqrt{\heff/2}(\hat a+\hat a^\dagger)$ and $\hat P=-i\sqrt{\heff/2}(\hat a-\hat a^\dagger)$. With $[\hat
X,\hat P]=i\heff$, $\heff$ is the effective Planck constant, photon numbers scale as $1/\heff$, and $\heff\to0$ at
fixed $\Ut$, $\Ft$ is the semiclassical limit. The term $U\hat a^\dagger\hat a$ cancels the Weyl-ordering shift of the
Kerr term, so the Weyl symbol of $\hat H$ is $H_W=\heff^{-1}[-\Delta I+\frac{\Ut}{2}I^2+\sqrt2\Ft X]$ up to a
constant, with the scaled intensity $I=(X^2+P^2)/2$, and the classical flow is the same for every
$\heff$~\cite{Seibold2026op,Seibold2026flow}. Frequencies are in units of $\Ut=1$. We use $\kappa=0.1$ and, unless
stated otherwise, $\Delta=0.2$ and $\Ft=0.02894$ (reference point). There the flow is bistable, with stable fixed points
$L$ (low intensity) and $H$ (high intensity) at $\bm x_L$ and $\bm x_H$, separated by a saddle $s$ at $\bm x_s$.

The Wigner function $\mathcal W(\bm x,t)$, $\bm x=(X,P)$, obeys~\cite{Vogel1989,Polkovnikov2010}
\begin{subequations}
\label{eq:wigner}
\begin{align}
\partial_t\mathcal W&=\mathcal L_1\mathcal W+\epsilon\,\mathcal L_2\mathcal W+\heff^2\,\mathcal L_3\mathcal W,
\label{eq:wignerfull}\\
\mathcal L_1\mathcal W&=-\nabla\cdot(\bm f\mathcal W),\label{eq:L1}\\
\mathcal L_2\mathcal W&=\tfrac{\kappa}{4}\nabla^2\mathcal W,\label{eq:L2}\\
\mathcal L_3\mathcal W&=-\tfrac{1}{8}(X\partial_P-P\partial_X)\nabla^2\mathcal W.\label{eq:L3}
\end{align}
\end{subequations}
Here, $\mathcal L_1$ generates the deterministic transport along the classical flow $\bm f=(qP-\kappa X/2,\,-qX-\kappa
P/2-\sqrt2\Ft)$ with the effective detuning $q=I-\Delta$. The isotropic diffusion $\epsilon\mathcal L_2$, with $\epsilon=\heff(1+2n_{\rm
th})$, contains vacuum and thermal noise. The term $\heff^2\mathcal L_3$ is the third-order Moyal term of
the Kerr nonlinearity, absent from any Fokker--Planck equation~\cite{Pawula1967}. Since $H_W$ is quartic, there are no
higher-order Moyal terms, and Eq.~\eqref{eq:wigner} is the exact Wigner representation of Eq.~\eqref{eq:master}.
Dropping $\mathcal L_3$ gives the TWA, a Fokker--Planck equation with generator $\mathcal L_1+\epsilon\mathcal L_2$.

\begin{table}[b]
\caption{\textit{The two resonators at the same noise strength $\epsilon$.}}
\label{tab:pair}
\begin{ruledtabular}
\begin{tabular}{lcc}
 & vacuum & thermal \\ \hline
reservoir occupation $n_{\rm th}$ & $0$ & $1/2$ \\
Planck constant $\heff$, Kerr $U=\heff\Ut$ & $\epsilon$, $\epsilon\Ut$ & $\epsilon/2$, $\epsilon\Ut/2$ \\
coherent drive $F=\Ft/\sqrt \heff$ & $\Ft/\sqrt\epsilon$ & $\sqrt2\Ft/\sqrt\epsilon$ \\
drift $\bm f$, diffusion $\epsilon\kappa/4$ & same & same \\
$\zeta=(\heff/\epsilon)^2$ & $1$ & $1/4$
\end{tabular}
\end{ruledtabular}
\end{table}

We now compare two resonators with the same TWA generator (Table~\ref{tab:pair}). They differ only in the weight of
$\mathcal L_3$, which in units of $\epsilon^2$ is
\begin{equation}
 \zeta=(\heff/\epsilon)^2=(1+2n_{\rm th})^{-2}.
 \label{eq:eps}
\end{equation}

\textit{Same diffusion model, opposite selection}---Fast relaxation leads to a mixture of the metastable
states with weights set by the preparation~\cite{Macieszczak2016,Seibold2026op}. Slow switching, carried by one real
Liouvillian eigenmode with gap $\Gamma$, then sets the stationary weights on the timescale $1/\Gamma$
[Fig.~\ref{fig:concept}(a)]. Linearizing the drift at the attractor $a\in\{L,H\}$, with Jacobian $J_a=\partial_{\bm
x}\bm f(\bm x_a)$, gives the covariance $\epsilon C_a$ of the Wigner function in the linear-noise
approximation~\cite{VanKampen2007}, from
\begin{equation}
J_aC_a+C_aJ_a^{\rm T}+\tfrac{\kappa}{2}\mathds{1}=0.
\label{eq:lyapunov}
\end{equation}
At $1/\epsilon=240$ the metastable Wigner covariances~\cite{Macieszczak2016}
differ between the two resonators by at most $2\%$ in the Frobenius norm, and each deviates from $\epsilon C_a$ by at
most $4\%$ [Fig.~\ref{fig:concept}(b)].

The weight of $H$ is measured by the slow left eigenoperator $\hat P_H$, normalized to $0$ in the metastable state
$L$ and $1$ in $H$~\cite{Macieszczak2016,Seibold2026op}. A coherent state (vacuum) or a displaced
thermal state ($n_{\rm th}=1/2$), both with Wigner covariance $(\epsilon/2)\mathds{1}$, is prepared at $\bm
x(u)=(1-u)\bm x_L+u\bm x_H$. Its weight $m_H(u)=\Tr[\hat P_H\hat\rho_0(u)]$ is the probability of $H$ once the fast
modes have decayed, and differs between the two resonators by at most $0.004$ [Fig.~\ref{fig:concept}(c)].

The slow dynamics nevertheless differ. Since $\hat P_H$ is affine in a left eigenoperator, $w_H(t)=\Tr[\hat P_H\hat\rho(t)]$
obeys $w_H(t)=\pi_H+[m_H(u)-\pi_H]e^{-\Gamma t}$ from $t=0$, with the stationary weight
$\pi_H=w_H(\infty)$~\cite{Macieszczak2016,Gaveau1997,Xiang2026a,Noachtar2026}. After the fast transients, $w_H(t)$ is the
population of $H$. Propagating Eq.~\eqref{eq:master} at $1/\epsilon=60$ and $100$ confirms this with an independent
Wigner readout (Supplemental Material (SM)~\cite{SelectionSM}, Sec.~S4). For preparation at $L$ the weights $m_H(0)$
nearly coincide, but $\pi_H$ and $\Gamma$ differ: $1/\Gamma_{\rm th}=8\times10^6/\Ut$ and $1/\Gamma_{\rm
vac}=2\times10^8/\Ut$ [Fig.~\ref{fig:concept}(d)]. Between the crossings of $m_H(u)$ with the dotted lines in
Fig.~\ref{fig:concept}(c), the excitation $m_H-\pi_H$ of the switching mode~\cite{Seibold2026op} has opposite signs, so $w_H(t)$ falls in vacuum and rises in the thermal resonator.

We define the occupation $p_H$ of $H$ by photon counting above the saddle
intensity $I_s$, $p_H=\Pr(n>I_s/\heff)$. At $1/\epsilon=240$, $p_H=0.176$ in vacuum and $0.987$ at $n_{\rm th}=1/2$, as does the Wigner weight $p_H^W$
[Figs.~\ref{fig:concept}(e,f)]: $L$ dominates in vacuum, $H$ in the thermal resonator. Replacing photon counting
by $p_H^W$ or $\pi_H$ changes $\ln(p_H/p_L)$ by at most $0.005$ at the tested sizes (SM, Sec.~S4).

In the two-state reduction, $\partial_tw_H=k_{L\to H}(1-w_H)-k_{H\to L}w_H$ with the constant directional rates
$k_{L\to H}=\Gamma\pi_H$ and $k_{H\to L}=\Gamma\pi_L$~\cite{Seibold2026op}, so $\pi_H/\pi_L=k_{L\to H}/k_{H\to L}$. To leading exponential order, $k_{a\to
b}\asymp\exp[-S_a(\zeta)/\epsilon]$, with $S_a$ the action of escape from $a$ to the common saddle $s$. Each resonator
is kept at its $n_{\rm th}$, so $\heff\propto\epsilon$ as $\epsilon$ decreases (Table~\ref{tab:pair}).
Multiplying the logarithmic population ratio by $\epsilon$ removes its leading divergence,
\begin{equation}
 R_\epsilon(\zeta)=\epsilon\ln(\pi_H/\pi_L)\;\xrightarrow{\epsilon\to0}\;R_\infty(\zeta)=S_H(\zeta)-S_L(\zeta),
 \label{eq:odds}
\end{equation}
where the stationary limit is taken at each $\epsilon$ before $\epsilon\to0$. In vacuum the photon-counted ratio
$p_H/p_L$ has the same limit (SM, Sec.~S2), and Laplace asymptotics of the exact stationary state~\cite{Drummond1980} gives
\begin{equation}
R_\infty^{\rm vac}(\Ft)=-2\int_{I_L}^{I_H}\ln\!\left(\frac{I[(\Delta-I)^2+\kappa^2/4]}{\Ft^2}\right)dI ,
\label{eq:rvac}
\end{equation}
$R_\infty^{\rm vac}=-0.0159919$ at the reference drive. For $n_{\rm th}=1/2$, calibrated extrapolations of the photon-counted ratios give
$R_\infty=0.01283$--$0.01295$, the spread over fit forms (SM, Sec.~S3). Hence $S_L>S_H$ in vacuum and $S_H>S_L$ in the thermal resonator. For preparation at $L$ and fixed $n_{\rm th}$, the difference $\Delta p_H=p_H^{\rm th}-p_H^{\rm vac}$ therefore obeys
\begin{equation}
 \lim_{t\to\infty}\lim_{\epsilon\to0}\Delta p_H(t,\epsilon)=0,\qquad \lim_{\epsilon\to0}\lim_{t\to\infty}\Delta p_H(t,\epsilon)=1 :
 \label{eq:limits}
\end{equation}
the semiclassical and the long-time limit do not commute.

\textit{Escape actions}---Near an attractor $\mathcal W$ varies on the scale $\sqrt\epsilon$ and the drift vanishes linearly, so
$\nabla\sim\epsilon^{-1/2}$ and $\bm f\sim\sqrt\epsilon$: $\mathcal L_1\mathcal W$ and $\epsilon\mathcal L_2\mathcal W$ are $O(\mathcal W)$, while
$\heff^2\mathcal L_3\mathcal W\sim\zeta\sqrt\epsilon\,\mathcal W$ is a small correction. For the escape we seek quasistationary solutions of the eikonal form
$\mathcal W(\bm x)\sim\exp[-S(\bm x)/\epsilon]$~\cite{Freidlin2012,MaierStein1997,Mylnikov2026}. Each derivative then brings
$\epsilon^{-1}$, and all three terms are of order $\epsilon^{-1}\mathcal W$ at fixed $\zeta>0$. With $\bm\pi=\nabla S$, this order gives $H_\zeta(\bm x,\bm\pi)=0$ and
\begin{equation}
 H_\zeta=\bm f\cdot\bm\pi+\tfrac{\kappa}{4}|\bm\pi|^2+\zeta H_3,\quad H_3=\tfrac{1}{8}(X\pi_P-P\pi_X)|\bm\pi|^2 .
 \label{eq:eikonal}
\end{equation}
For $\zeta=0$ this is the Freidlin--Wentzell Hamiltonian of the diffusion~\cite{Graham1984}, and $\zeta H_3$ is
the cubic vertex of the Keldysh action~\cite{Thompson2023}. For
$\zeta>0$, $H_\zeta$ is not convex in $\bm\pi$ and $\mathcal W$ is a quasiprobability~\cite{Pawula1967}, so the
minimum principle that singles out the escape path does not apply and not every solution
contributes~\cite{Mylnikov2026}.

A boundary-value solver continues the diffusion paths at $\zeta=0$ in small steps to
$\zeta=1$, each solve seeded by the previous one (SM, Sec.~S5). Figures~\ref{fig:escape}(a,b) show them at $\zeta=0$, $1/4$ and $1$.
Three checks support these branches. At $\zeta=1$ both actions equal their closed vacuum forms (End Matter), and their
difference reproduces Eq.~\eqref{eq:rvac} to $10^{-8}$. At $\zeta=1/4$ and $1$ the individual actions agree within
$4\times10^{-4}$ with the extrapolated exponents of the directional rates [Fig.~\ref{fig:escape}(d); SM, Sec.~S5]. At
$\zeta=1/4$, $S_H-S_L=0.012922$ lies in the thermal interval $[0.01283,0.01295]$. From $\zeta=0$
to $1$, $S_L$ rises by $0.0276$ and $S_H$ drops by $0.0061$ [Fig.~\ref{fig:escape}(c)]: the reversal comes mainly from the
increase of $S_L$.

\begin{figure}[!t]
\centering\includegraphics[width=\columnwidth]{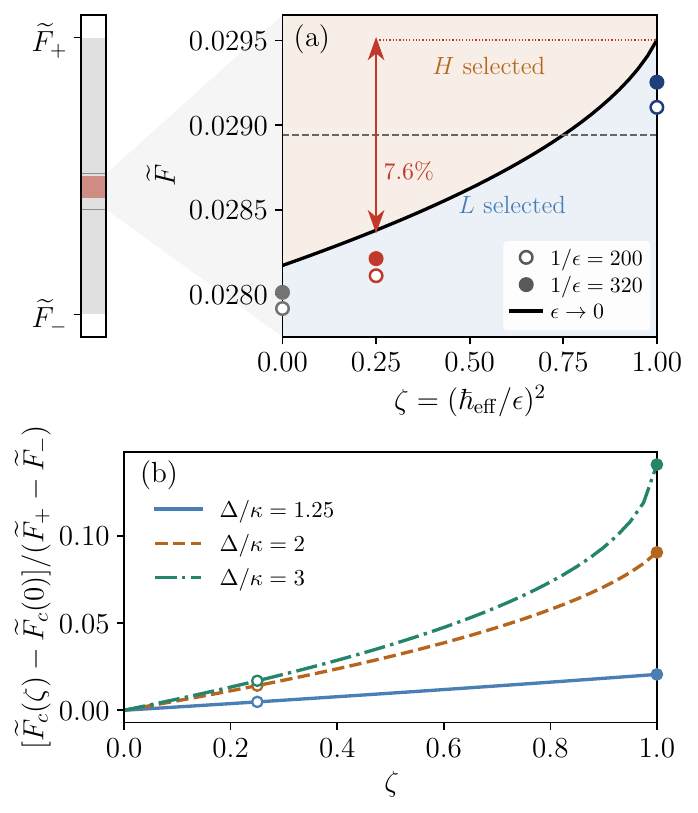}
\caption{\textit{The coexistence drive depends continuously on $\zeta$; the bistable interval does not.}
(a) $\Delta=0.2$, $\kappa=0.1$. Black: weak-noise coexistence drive $\Ft_c(\zeta)$, where $S_L=S_H$. Circles: drives $\Ft_{\rm eq}(\epsilon,\zeta)$ of equal finite-noise Wigner weights. Gray dashed:
$\Ft=0.02894$. Left bar: bistable interval between the saddle-node drives $\Ft_\pm$, and zoomed window. Red arrow and bar
segment: window $\Ft_c(1/4)<\Ft<\Ft_c(1)$ of opposite selection.
(b) Shift of $\Ft_c$ from the TWA value in units of the bistable interval for $\Delta/\kappa=1.25$, $2$ and $3$.
Circles: $\zeta=1/4$ (open) and $1$ (filled).}
\label{fig:coexistence}
\end{figure}

\begin{figure*}[t]
\centering\includegraphics[width=0.96\textwidth]{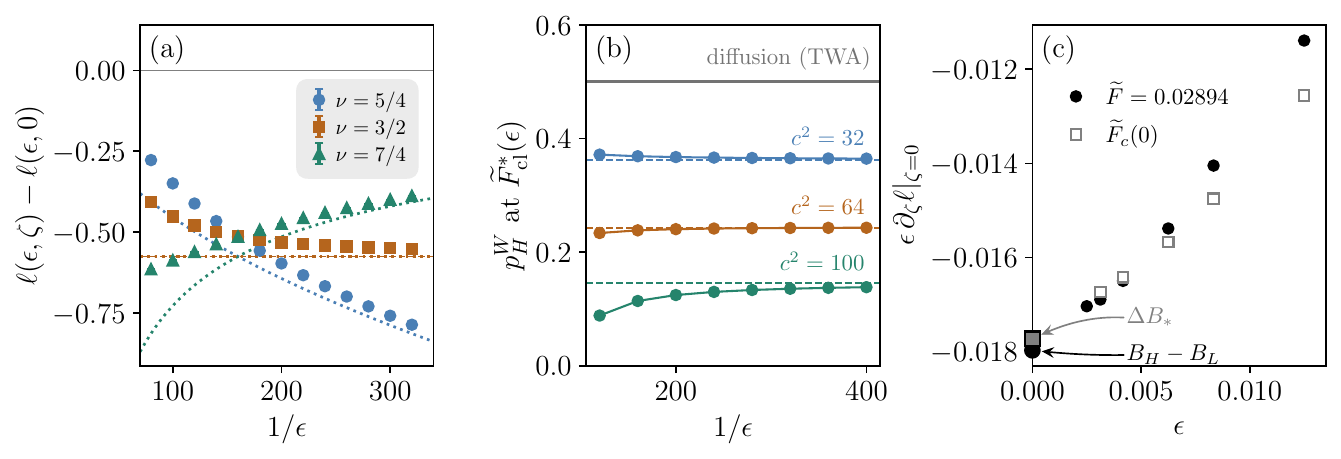}
\caption{\textit{The TWA recovers the stationary log ratio only for $\heff\ll\epsilon^{3/2}$} (smooth branches,
convergent relative prefactors, $\Delta B\neq0$).
(a) $\Delta\ell$ of the Wigner weights at $\Ft=0.02894$ along $\heff=c\,\epsilon^\nu$, $\nu=5/4$, $3/2$, $7/4$, $c$ fixed by $\zeta=1/5$ at $1/\epsilon=160$. Dotted: $\Delta B\,\zeta/\epsilon$ [Eq.~\eqref{eq:crossover}].
Dashed: the $\nu=3/2$ limit $c^2\Delta B$.
(b) Quantum $p_H^W$ along $\heff=c\,\epsilon^{3/2}$ at the retuned drive $\Ft_{\rm cl}^*(\epsilon)$, where
the TWA gives $p_H^W=1/2$. Dashed: predicted limits $[1+e^{-c^2\Delta B_*}]^{-1}$.
(c) Response $\epsilon\,\partial_\zeta\ell|_{\zeta=0}$ of the stationary TWA log ratio to $\mathcal L_3$ at $\Ft=0.02894$
and at the equal-action root $\Ft_c(0)$. At $\epsilon=0$: $\Delta B=B_H-B_L$ and $\Delta B_*$.}
\label{fig:scaling}
\end{figure*}

\textit{Shifted coexistence}---Solving $S_L(\zeta)=S_H(\zeta)$
for $\Ft$ gives the weak-noise coexistence drive $\Ft_c(\zeta)$ [Fig.~\ref{fig:coexistence}(a)]. On the computed curve, increasing $\zeta$ shifts it monotonically from its diffusion value at $\zeta=0$,
while the spinodals $\Ft_\pm$, set by the common drift alone, stay fixed. For $\Ft_c(1/4)<\Ft<\Ft_c(1)$, $7.6\%$ of the bistable range, the
vacuum and the thermal resonator select opposite states. This window grows from $1.6\%$ at
$\Delta/\kappa=1.25$ to $12.4\%$ at $\Delta/\kappa=3$ [circles in Fig.~\ref{fig:coexistence}(b)]. At finite noise we instead tune $\Ft$ until the stationary Wigner weight of $I>I_s$ is $1/2$. These drives
$\Ft_{\rm eq}(\epsilon,\zeta)$ approach the action roots from below at the computed sizes
[circles in Fig.~\ref{fig:coexistence}(a); SM, Sec.~S6].

\textit{When does the TWA recover the stationary log ratio?}---Along a smooth branch, first-order perturbation of
Eq.~\eqref{eq:eikonal} gives $S_a(\zeta)=S_a(0)+\zeta B_a+O(\zeta^2)$, with $B_a=-\int H_3\,dt$ along the $\zeta=0$
escape path from $a$ ($H_3$ from Eq.~\eqref{eq:eikonal}), so the actions recover their diffusion values for $\heff\ll\epsilon$.
In the stationary log ratio $\ell(\epsilon,\zeta)=\ln(p_H/p_L)$, however, they are divided by $\epsilon$. Since $\ell$
itself diverges, we say that the TWA recovers it if $\Delta\ell=\ell(\epsilon,\zeta)-\ell(\epsilon,0)\to0$ along the joint
limit $(\epsilon,\zeta)\to(0,0)$, comparing at equal $\epsilon$, drive and readout. Assuming smooth branches and a
prefactor ratio $A_L/A_H$ of the rates $k_a=A_ae^{-S_a/\epsilon}$ that tends to its $\zeta=0$ value along this limit, Eq.~\eqref{eq:odds} gives, with $\Delta B=B_H-B_L$,
\begin{equation}
 \Delta\ell=\Delta B\,\frac{\zeta}{\epsilon}+O\!\left(\frac{\zeta^2}{\epsilon}\right)+o(1),\qquad
 \frac{\zeta}{\epsilon}=\frac{\heff^2}{\epsilon^3},
\label{eq:crossover}
\end{equation}
where $o(1)$ includes the correction from the relative rate prefactors and vanishes along the joint limit (SM, Sec.~S7).
If $\Delta B\neq0$, $\Delta\ell\to0$ thus requires $\heff\ll\epsilon^{3/2}$ (Table~\ref{tab:regimes}). For
$\heff=c\,\epsilon^{3/2}$, $\Delta\ell\to c^2\Delta B$ at fixed drive. The same threshold holds for other analytic nonlinearities whenever the leading
correction to the action difference is linear in $\zeta$ and nonzero (End Matter).

\begin{table}[!b]
\caption{\textit{What becomes classical along $\heff\to0$ at fixed drift.} Rows 2--3: smooth escape branches. Row 3
also convergent relative prefactors and $\Delta B\neq0$.}
\label{tab:regimes}
\begin{ruledtabular}
\begin{tabular}{lp{0.62\columnwidth}}
 condition & classical quantity \\ \hline
 any $\zeta$ & common drift, fixed points, basins (exactly); leading local covariances (as $\epsilon\to0$) \\
 $\heff\ll\epsilon$ & escape actions $S_a$ \\
 $\heff\ll\epsilon^{3/2}$ & TWA stationary log ratio ($\Delta\ell\to0$), hence $p_H\to1/2$ at the finite-$\epsilon$ TWA equal-weight drive
\end{tabular}
\end{ruledtabular}
\end{table}

We test Eq.~\eqref{eq:crossover} at the reference point along $\heff=c\epsilon^\nu$, with Wigner weights for both
[Fig.~\ref{fig:scaling}(a)]. Over $1/\epsilon=80$--$320$ the difference grows along
$\nu=5/4$, shrinks along $\nu=7/4$, and approaches $c^2\Delta B=-0.575$ on the marginal path $\nu=3/2$. Beyond the action part, the remainder is nearly
independent of $\epsilon$ over this range and approximately linear in $\zeta$, supporting the prefactor assumption of Eq.~\eqref{eq:crossover} (SM, Sec.~S7). The linear response of the stationary TWA log ratio to $\mathcal L_3$ confirms the slope
[Fig.~\ref{fig:scaling}(c); End Matter].

Away from coexistence, $\heff\ll\epsilon$ suffices for quantum and TWA to select the same attractor even if
$\Delta\ell$ stays finite, but at coexistence the offset sets the weights. We tune $\Ft$ at each $\epsilon$ to
$\Ft_{\rm cl}^*(\epsilon)=\Ft_{\rm eq}(\epsilon,0)$, where the TWA has $p_H^W=1/2$ (its limit is $\Ft_c(0)$), and follow
$\heff=c\epsilon^{3/2}$. Under the same assumptions,
Eq.~\eqref{eq:crossover} predicts that the quantum weight tends to $[1+\exp(-c^2\Delta B_*)]^{-1}$, with
$\Delta B_*=-0.01772$ at $\Ft_c(0)$. Extrapolated to $\epsilon\to0$, the quantum Wigner weights agree with this prediction within $0.0012$ for $c^2=32$, $64$
and $100$ [Fig.~\ref{fig:scaling}(b)]. Along this path the escape actions become classical, but the stationary weights do not.

\textit{Discussion}---No single classical diffusion
describes both resonators at stationarity,
although a description with non-Gaussian or
jump noise is not ruled out.
Switching at first-order transitions
has been measured in Kerr resonators~\cite{Chen2023,Beaulieu2025},
as have activation barriers in micromechanical
oscillators~\cite{Chan2007,Chan2008,Chan2008a}.
Injected Gaussian noise can emulate
the diffusion limit ($\zeta=0$)~\cite{Boness2026}.
Among three coexisting attractors the selected state
also changes at the tested parameters (SM, Sec.~S8).
Open questions are selection between
limit cycles~\cite{Nowoczyn2026Escape} and, in stochastic
inflation, whether microscopic theories with the same
leading stochastic description predict different branching
probabilities between competing vacua~\cite{Noorbala2018,
	Cohen2021,Cohen2023,Green2026} (End Matter).

Our results reveal a hierarchy of quantum--classical
correspondence beyond finite-time correspondence~\cite{Hernandez2025,Hernandez2025a}
(End Matter).
Classical local fluctuations do not guarantee classical
escape actions ($\heff\ll\epsilon$).
Even when the actions converge, recovering classical
stationary populations at coexistence generally requires
$\heff\ll\epsilon^{3/2}$,
provided the relative rate prefactors converge.
Quantum corrections that are negligible for local
fluctuations can therefore decide which attractor
is selected.

\begin{acknowledgments}
I am grateful for the many scientific exchanges that
inspired this work. I particularly thank C. Nowoczyn for helpful feedback on the manuscript.
This work was supported by the Deutsche Forschungsgemeinschaft
(DFG, German Research Foundation) through the Heisenberg
Programme (Project No.~449653034) and SFB~1432
(Project No.~425217212).
\end{acknowledgments}

\FloatBarrier
\bibliography{refs_selection_v07}

\begin{thebibliography}{111}%
\makeatletter
\providecommand \@ifxundefined [1]{%
 \@ifx{#1\undefined}
}%
\providecommand \@ifnum [1]{%
 \ifnum #1\expandafter \@firstoftwo
 \else \expandafter \@secondoftwo
 \fi
}%
\providecommand \@ifx [1]{%
 \ifx #1\expandafter \@firstoftwo
 \else \expandafter \@secondoftwo
 \fi
}%
\providecommand \natexlab [1]{#1}%
\providecommand \enquote  [1]{``#1''}%
\providecommand \bibnamefont  [1]{#1}%
\providecommand \bibfnamefont [1]{#1}%
\providecommand \citenamefont [1]{#1}%
\providecommand \href@noop [0]{\@secondoftwo}%
\providecommand \href [0]{\begingroup \@sanitize@url \@href}%
\providecommand \@href[1]{\@@startlink{#1}\@@href}%
\providecommand \@@href[1]{\endgroup#1\@@endlink}%
\providecommand \@sanitize@url [0]{\catcode `\\12\catcode `\$12\catcode
  `\&12\catcode `\#12\catcode `\^12\catcode `\_12\catcode `\%12\relax}%
\providecommand \@@startlink[1]{}%
\providecommand \@@endlink[0]{}%
\providecommand \url  [0]{\begingroup\@sanitize@url \@url }%
\providecommand \@url [1]{\endgroup\@href {#1}{\urlprefix }}%
\providecommand \urlprefix  [0]{URL }%
\providecommand \Eprint [0]{\href }%
\providecommand \doibase [0]{https://doi.org/}%
\providecommand \selectlanguage [0]{\@gobble}%
\providecommand \bibinfo  [0]{\@secondoftwo}%
\providecommand \bibfield  [0]{\@secondoftwo}%
\providecommand \translation [1]{[#1]}%
\providecommand \BibitemOpen [0]{}%
\providecommand \bibitemStop [0]{}%
\providecommand \bibitemNoStop [0]{.\EOS\space}%
\providecommand \EOS [0]{\spacefactor3000\relax}%
\providecommand \BibitemShut  [1]{\csname bibitem#1\endcsname}%
\let\auto@bib@innerbib\@empty
\bibitem [{\citenamefont {Gibbs}\ \emph {et~al.}(1976)\citenamefont {Gibbs},
  \citenamefont {McCall},\ and\ \citenamefont {Venkatesan}}]{Gibbs1976}%
  \BibitemOpen
  \bibfield  {author} {\bibinfo {author} {\bibfnamefont {H.~M.}\ \bibnamefont
  {Gibbs}}, \bibinfo {author} {\bibfnamefont {S.~L.}\ \bibnamefont {McCall}},\
  and\ \bibinfo {author} {\bibfnamefont {T.~N.~C.}\ \bibnamefont
  {Venkatesan}},\ }\bibfield  {title} {\bibinfo {title} {Differential gain and
  bistability using a sodium-filled {F}abry-{P}erot interferometer},\ }\href
  {https://doi.org/10.1103/PhysRevLett.36.1135} {\bibfield  {journal} {\bibinfo
   {journal} {Phys. Rev. Lett.}\ }\textbf {\bibinfo {volume} {36}},\ \bibinfo
  {pages} {1135} (\bibinfo {year} {1976})}\BibitemShut {NoStop}%
\bibitem [{\citenamefont {Drummond}\ and\ \citenamefont
  {Walls}(1980)}]{Drummond1980}%
  \BibitemOpen
  \bibfield  {author} {\bibinfo {author} {\bibfnamefont {P.~D.}\ \bibnamefont
  {Drummond}}\ and\ \bibinfo {author} {\bibfnamefont {D.~F.}\ \bibnamefont
  {Walls}},\ }\bibfield  {title} {\bibinfo {title} {Quantum theory of optical
  bistability. {I}. {N}onlinear polarisability model},\ }\href
  {https://doi.org/10.1088/0305-4470/13/2/034} {\bibfield  {journal} {\bibinfo
  {journal} {J. Phys. A: Math. Gen.}\ }\textbf {\bibinfo {volume} {13}},\
  \bibinfo {pages} {725} (\bibinfo {year} {1980})}\BibitemShut {NoStop}%
\bibitem [{\citenamefont {Bartolo}\ \emph {et~al.}(2016)\citenamefont
  {Bartolo}, \citenamefont {Minganti}, \citenamefont {Casteels},\ and\
  \citenamefont {Ciuti}}]{Bartolo2016}%
  \BibitemOpen
  \bibfield  {author} {\bibinfo {author} {\bibfnamefont {N.}~\bibnamefont
  {Bartolo}}, \bibinfo {author} {\bibfnamefont {F.}~\bibnamefont {Minganti}},
  \bibinfo {author} {\bibfnamefont {W.}~\bibnamefont {Casteels}},\ and\
  \bibinfo {author} {\bibfnamefont {C.}~\bibnamefont {Ciuti}},\ }\bibfield
  {title} {\bibinfo {title} {Exact steady state of a {K}err resonator with one-
  and two-photon driving and dissipation: Controllable {W}igner-function
  multimodality and dissipative phase transitions},\ }\href
  {https://doi.org/10.1103/PhysRevA.94.033841} {\bibfield  {journal} {\bibinfo
  {journal} {Phys. Rev. A}\ }\textbf {\bibinfo {volume} {94}},\ \bibinfo
  {pages} {033841} (\bibinfo {year} {2016})}\BibitemShut {NoStop}%
\bibitem [{\citenamefont {Casteels}\ \emph {et~al.}(2017)\citenamefont
  {Casteels}, \citenamefont {Fazio},\ and\ \citenamefont
  {Ciuti}}]{Casteels2017}%
  \BibitemOpen
  \bibfield  {author} {\bibinfo {author} {\bibfnamefont {W.}~\bibnamefont
  {Casteels}}, \bibinfo {author} {\bibfnamefont {R.}~\bibnamefont {Fazio}},\
  and\ \bibinfo {author} {\bibfnamefont {C.}~\bibnamefont {Ciuti}},\ }\bibfield
   {title} {\bibinfo {title} {Critical dynamical properties of a first-order
  dissipative phase transition},\ }\href
  {https://doi.org/10.1103/PhysRevA.95.012128} {\bibfield  {journal} {\bibinfo
  {journal} {Phys. Rev. A}\ }\textbf {\bibinfo {volume} {95}},\ \bibinfo
  {pages} {012128} (\bibinfo {year} {2017})}\BibitemShut {NoStop}%
\bibitem [{\citenamefont {Minganti}\ \emph {et~al.}(2018)\citenamefont
  {Minganti}, \citenamefont {Biella}, \citenamefont {Bartolo},\ and\
  \citenamefont {Ciuti}}]{Minganti2018}%
  \BibitemOpen
  \bibfield  {author} {\bibinfo {author} {\bibfnamefont {F.}~\bibnamefont
  {Minganti}}, \bibinfo {author} {\bibfnamefont {A.}~\bibnamefont {Biella}},
  \bibinfo {author} {\bibfnamefont {N.}~\bibnamefont {Bartolo}},\ and\ \bibinfo
  {author} {\bibfnamefont {C.}~\bibnamefont {Ciuti}},\ }\bibfield  {title}
  {\bibinfo {title} {Spectral theory of {L}iouvillians for dissipative phase
  transitions},\ }\href {https://doi.org/10.1103/PhysRevA.98.042118} {\bibfield
   {journal} {\bibinfo  {journal} {Phys. Rev. A}\ }\textbf {\bibinfo {volume}
  {98}},\ \bibinfo {pages} {042118} (\bibinfo {year} {2018})}\BibitemShut
  {NoStop}%
\bibitem [{\citenamefont {Macieszczak}\ \emph {et~al.}(2016)\citenamefont
  {Macieszczak}, \citenamefont {Gu{\c{t}}{\u{a}}}, \citenamefont {Lesanovsky},\
  and\ \citenamefont {Garrahan}}]{Macieszczak2016}%
  \BibitemOpen
  \bibfield  {author} {\bibinfo {author} {\bibfnamefont {K.}~\bibnamefont
  {Macieszczak}}, \bibinfo {author} {\bibfnamefont {M.}~\bibnamefont
  {Gu{\c{t}}{\u{a}}}}, \bibinfo {author} {\bibfnamefont {I.}~\bibnamefont
  {Lesanovsky}},\ and\ \bibinfo {author} {\bibfnamefont {J.~P.}\ \bibnamefont
  {Garrahan}},\ }\bibfield  {title} {\bibinfo {title} {Towards a theory of
  metastability in open quantum dynamics},\ }\href
  {https://doi.org/10.1103/PhysRevLett.116.240404} {\bibfield  {journal}
  {\bibinfo  {journal} {Phys. Rev. Lett.}\ }\textbf {\bibinfo {volume} {116}},\
  \bibinfo {pages} {240404} (\bibinfo {year} {2016})}\BibitemShut {NoStop}%
\bibitem [{\citenamefont {Rodriguez}\ \emph {et~al.}(2017)\citenamefont
  {Rodriguez}, \citenamefont {Casteels}, \citenamefont {Storme}, \citenamefont
  {Carlon~Zambon}, \citenamefont {Sagnes}, \citenamefont {Le~Gratiet},
  \citenamefont {Galopin}, \citenamefont {Lema{\^\i}tre}, \citenamefont {Amo},
  \citenamefont {Ciuti},\ and\ \citenamefont {Bloch}}]{Rodriguez2017}%
  \BibitemOpen
  \bibfield  {author} {\bibinfo {author} {\bibfnamefont {S.~R.~K.}\
  \bibnamefont {Rodriguez}}, \bibinfo {author} {\bibfnamefont {W.}~\bibnamefont
  {Casteels}}, \bibinfo {author} {\bibfnamefont {F.}~\bibnamefont {Storme}},
  \bibinfo {author} {\bibfnamefont {N.}~\bibnamefont {Carlon~Zambon}}, \bibinfo
  {author} {\bibfnamefont {I.}~\bibnamefont {Sagnes}}, \bibinfo {author}
  {\bibfnamefont {L.}~\bibnamefont {Le~Gratiet}}, \bibinfo {author}
  {\bibfnamefont {E.}~\bibnamefont {Galopin}}, \bibinfo {author} {\bibfnamefont
  {A.}~\bibnamefont {Lema{\^\i}tre}}, \bibinfo {author} {\bibfnamefont
  {A.}~\bibnamefont {Amo}}, \bibinfo {author} {\bibfnamefont {C.}~\bibnamefont
  {Ciuti}},\ and\ \bibinfo {author} {\bibfnamefont {J.}~\bibnamefont {Bloch}},\
  }\bibfield  {title} {\bibinfo {title} {Probing a dissipative phase transition
  via dynamical optical hysteresis},\ }\href
  {https://doi.org/10.1103/PhysRevLett.118.247402} {\bibfield  {journal}
  {\bibinfo  {journal} {Phys. Rev. Lett.}\ }\textbf {\bibinfo {volume} {118}},\
  \bibinfo {pages} {247402} (\bibinfo {year} {2017})}\BibitemShut {NoStop}%
\bibitem [{\citenamefont {Fink}\ \emph {et~al.}(2018)\citenamefont {Fink},
  \citenamefont {Schade}, \citenamefont {H{\"o}fling}, \citenamefont
  {Schneider},\ and\ \citenamefont {Imamoglu}}]{Fink2018}%
  \BibitemOpen
  \bibfield  {author} {\bibinfo {author} {\bibfnamefont {T.}~\bibnamefont
  {Fink}}, \bibinfo {author} {\bibfnamefont {A.}~\bibnamefont {Schade}},
  \bibinfo {author} {\bibfnamefont {S.}~\bibnamefont {H{\"o}fling}}, \bibinfo
  {author} {\bibfnamefont {C.}~\bibnamefont {Schneider}},\ and\ \bibinfo
  {author} {\bibfnamefont {A.}~\bibnamefont {Imamoglu}},\ }\bibfield  {title}
  {\bibinfo {title} {Signatures of a dissipative phase transition in photon
  correlation measurements},\ }\href
  {https://doi.org/10.1038/s41567-017-0020-9} {\bibfield  {journal} {\bibinfo
  {journal} {Nat. Phys.}\ }\textbf {\bibinfo {volume} {14}},\ \bibinfo {pages}
  {365} (\bibinfo {year} {2018})}\BibitemShut {NoStop}%
\bibitem [{\citenamefont {Fink}\ \emph {et~al.}(2017)\citenamefont {Fink},
  \citenamefont {Dombi}, \citenamefont {Vukics}, \citenamefont {Wallraff},\
  and\ \citenamefont {Domokos}}]{Fink2017}%
  \BibitemOpen
  \bibfield  {author} {\bibinfo {author} {\bibfnamefont {J.~M.}\ \bibnamefont
  {Fink}}, \bibinfo {author} {\bibfnamefont {A.}~\bibnamefont {Dombi}},
  \bibinfo {author} {\bibfnamefont {A.}~\bibnamefont {Vukics}}, \bibinfo
  {author} {\bibfnamefont {A.}~\bibnamefont {Wallraff}},\ and\ \bibinfo
  {author} {\bibfnamefont {P.}~\bibnamefont {Domokos}},\ }\bibfield  {title}
  {\bibinfo {title} {Observation of the photon-blockade breakdown phase
  transition},\ }\href {https://doi.org/10.1103/PhysRevX.7.011012} {\bibfield
  {journal} {\bibinfo  {journal} {Phys. Rev. X}\ }\textbf {\bibinfo {volume}
  {7}},\ \bibinfo {pages} {011012} (\bibinfo {year} {2017})}\BibitemShut
  {NoStop}%
\bibitem [{\citenamefont {Fitzpatrick}\ \emph {et~al.}(2017)\citenamefont
  {Fitzpatrick}, \citenamefont {Sundaresan}, \citenamefont {Li}, \citenamefont
  {Koch},\ and\ \citenamefont {Houck}}]{Fitzpatrick2017}%
  \BibitemOpen
  \bibfield  {author} {\bibinfo {author} {\bibfnamefont {M.}~\bibnamefont
  {Fitzpatrick}}, \bibinfo {author} {\bibfnamefont {N.~M.}\ \bibnamefont
  {Sundaresan}}, \bibinfo {author} {\bibfnamefont {A.~C.~Y.}\ \bibnamefont
  {Li}}, \bibinfo {author} {\bibfnamefont {J.}~\bibnamefont {Koch}},\ and\
  \bibinfo {author} {\bibfnamefont {A.~A.}\ \bibnamefont {Houck}},\ }\bibfield
  {title} {\bibinfo {title} {Observation of a dissipative phase transition in a
  one-dimensional circuit {QED} lattice},\ }\href
  {https://doi.org/10.1103/PhysRevX.7.011016} {\bibfield  {journal} {\bibinfo
  {journal} {Phys. Rev. X}\ }\textbf {\bibinfo {volume} {7}},\ \bibinfo {pages}
  {011016} (\bibinfo {year} {2017})}\BibitemShut {NoStop}%
\bibitem [{\citenamefont {Brookes}\ \emph {et~al.}(2021)\citenamefont
  {Brookes}, \citenamefont {Tancredi}, \citenamefont {Patterson}, \citenamefont
  {Rahamim}, \citenamefont {Esposito}, \citenamefont {Mavrogordatos},
  \citenamefont {Leek}, \citenamefont {Ginossar},\ and\ \citenamefont
  {Szymanska}}]{Brookes2021}%
  \BibitemOpen
  \bibfield  {author} {\bibinfo {author} {\bibfnamefont {P.}~\bibnamefont
  {Brookes}}, \bibinfo {author} {\bibfnamefont {G.}~\bibnamefont {Tancredi}},
  \bibinfo {author} {\bibfnamefont {A.~D.}\ \bibnamefont {Patterson}}, \bibinfo
  {author} {\bibfnamefont {J.}~\bibnamefont {Rahamim}}, \bibinfo {author}
  {\bibfnamefont {M.}~\bibnamefont {Esposito}}, \bibinfo {author}
  {\bibfnamefont {T.~K.}\ \bibnamefont {Mavrogordatos}}, \bibinfo {author}
  {\bibfnamefont {P.~J.}\ \bibnamefont {Leek}}, \bibinfo {author}
  {\bibfnamefont {E.}~\bibnamefont {Ginossar}},\ and\ \bibinfo {author}
  {\bibfnamefont {M.~H.}\ \bibnamefont {Szymanska}},\ }\bibfield  {title}
  {\bibinfo {title} {Critical slowing down in circuit quantum
  electrodynamics},\ }\href {https://doi.org/10.1126/sciadv.abe9492} {\bibfield
   {journal} {\bibinfo  {journal} {Sci. Adv.}\ }\textbf {\bibinfo {volume}
  {7}},\ \bibinfo {pages} {eabe9492} (\bibinfo {year} {2021})}\BibitemShut
  {NoStop}%
\bibitem [{\citenamefont {Sett}\ \emph {et~al.}(2024)\citenamefont {Sett},
  \citenamefont {Hassani}, \citenamefont {Phan}, \citenamefont {Barzanjeh},
  \citenamefont {Vukics},\ and\ \citenamefont {Fink}}]{Sett2024}%
  \BibitemOpen
  \bibfield  {author} {\bibinfo {author} {\bibfnamefont {R.}~\bibnamefont
  {Sett}}, \bibinfo {author} {\bibfnamefont {F.}~\bibnamefont {Hassani}},
  \bibinfo {author} {\bibfnamefont {D.}~\bibnamefont {Phan}}, \bibinfo {author}
  {\bibfnamefont {S.}~\bibnamefont {Barzanjeh}}, \bibinfo {author}
  {\bibfnamefont {A.}~\bibnamefont {Vukics}},\ and\ \bibinfo {author}
  {\bibfnamefont {J.~M.}\ \bibnamefont {Fink}},\ }\bibfield  {title} {\bibinfo
  {title} {Emergent macroscopic bistability induced by a single superconducting
  qubit},\ }\href {https://doi.org/10.1103/PRXQuantum.5.010327} {\bibfield
  {journal} {\bibinfo  {journal} {PRX Quantum}\ }\textbf {\bibinfo {volume}
  {5}},\ \bibinfo {pages} {010327} (\bibinfo {year} {2024})}\BibitemShut
  {NoStop}%
\bibitem [{\citenamefont {Chen}\ \emph {et~al.}(2023)\citenamefont {Chen},
  \citenamefont {Fischer}, \citenamefont {Nojiri}, \citenamefont {Renger},
  \citenamefont {Xie}, \citenamefont {Partanen}, \citenamefont {Pogorzalek},
  \citenamefont {Fedorov}, \citenamefont {Marx}, \citenamefont {Deppe},\ and\
  \citenamefont {Gross}}]{Chen2023}%
  \BibitemOpen
  \bibfield  {author} {\bibinfo {author} {\bibfnamefont {Q.-M.}\ \bibnamefont
  {Chen}}, \bibinfo {author} {\bibfnamefont {M.}~\bibnamefont {Fischer}},
  \bibinfo {author} {\bibfnamefont {Y.}~\bibnamefont {Nojiri}}, \bibinfo
  {author} {\bibfnamefont {M.}~\bibnamefont {Renger}}, \bibinfo {author}
  {\bibfnamefont {E.}~\bibnamefont {Xie}}, \bibinfo {author} {\bibfnamefont
  {M.}~\bibnamefont {Partanen}}, \bibinfo {author} {\bibfnamefont
  {S.}~\bibnamefont {Pogorzalek}}, \bibinfo {author} {\bibfnamefont {K.~G.}\
  \bibnamefont {Fedorov}}, \bibinfo {author} {\bibfnamefont {A.}~\bibnamefont
  {Marx}}, \bibinfo {author} {\bibfnamefont {F.}~\bibnamefont {Deppe}},\ and\
  \bibinfo {author} {\bibfnamefont {R.}~\bibnamefont {Gross}},\ }\bibfield
  {title} {\bibinfo {title} {Quantum behavior of the {D}uffing oscillator at
  the dissipative phase transition},\ }\href
  {https://doi.org/10.1038/s41467-023-38217-x} {\bibfield  {journal} {\bibinfo
  {journal} {Nat. Commun.}\ }\textbf {\bibinfo {volume} {14}},\ \bibinfo
  {pages} {2896} (\bibinfo {year} {2023})}\BibitemShut {NoStop}%
\bibitem [{\citenamefont {Beaulieu}\ \emph
  {et~al.}(2025{\natexlab{a}})\citenamefont {Beaulieu}, \citenamefont
  {Minganti}, \citenamefont {Frasca}, \citenamefont {Savona}, \citenamefont
  {Felicetti}, \citenamefont {Di~Candia},\ and\ \citenamefont
  {Scarlino}}]{Beaulieu2025}%
  \BibitemOpen
  \bibfield  {author} {\bibinfo {author} {\bibfnamefont {G.}~\bibnamefont
  {Beaulieu}}, \bibinfo {author} {\bibfnamefont {F.}~\bibnamefont {Minganti}},
  \bibinfo {author} {\bibfnamefont {S.}~\bibnamefont {Frasca}}, \bibinfo
  {author} {\bibfnamefont {V.}~\bibnamefont {Savona}}, \bibinfo {author}
  {\bibfnamefont {S.}~\bibnamefont {Felicetti}}, \bibinfo {author}
  {\bibfnamefont {R.}~\bibnamefont {Di~Candia}},\ and\ \bibinfo {author}
  {\bibfnamefont {P.}~\bibnamefont {Scarlino}},\ }\bibfield  {title} {\bibinfo
  {title} {Observation of first- and second-order dissipative phase transitions
  in a two-photon driven {K}err resonator},\ }\href
  {https://doi.org/10.1038/s41467-025-56830-w} {\bibfield  {journal} {\bibinfo
  {journal} {Nat. Commun.}\ }\textbf {\bibinfo {volume} {16}},\ \bibinfo
  {pages} {1954} (\bibinfo {year} {2025}{\natexlab{a}})}\BibitemShut {NoStop}%
\bibitem [{\citenamefont {Beaulieu}\ \emph
  {et~al.}(2025{\natexlab{b}})\citenamefont {Beaulieu}, \citenamefont
  {Minganti}, \citenamefont {Frasca}, \citenamefont {Scigliuzzo}, \citenamefont
  {Felicetti}, \citenamefont {Di~Candia},\ and\ \citenamefont
  {Scarlino}}]{Beaulieu2025a}%
  \BibitemOpen
  \bibfield  {author} {\bibinfo {author} {\bibfnamefont {G.}~\bibnamefont
  {Beaulieu}}, \bibinfo {author} {\bibfnamefont {F.}~\bibnamefont {Minganti}},
  \bibinfo {author} {\bibfnamefont {S.}~\bibnamefont {Frasca}}, \bibinfo
  {author} {\bibfnamefont {M.}~\bibnamefont {Scigliuzzo}}, \bibinfo {author}
  {\bibfnamefont {S.}~\bibnamefont {Felicetti}}, \bibinfo {author}
  {\bibfnamefont {R.}~\bibnamefont {Di~Candia}},\ and\ \bibinfo {author}
  {\bibfnamefont {P.}~\bibnamefont {Scarlino}},\ }\bibfield  {title} {\bibinfo
  {title} {Criticality-enhanced quantum sensing with a parametric
  superconducting resonator},\ }\href
  {https://doi.org/10.1103/PRXQuantum.6.020301} {\bibfield  {journal} {\bibinfo
   {journal} {PRX Quantum}\ }\textbf {\bibinfo {volume} {6}},\ \bibinfo {pages}
  {020301} (\bibinfo {year} {2025}{\natexlab{b}})}\BibitemShut {NoStop}%
\bibitem [{\citenamefont {Siddiqi}\ \emph {et~al.}(2004)\citenamefont
  {Siddiqi}, \citenamefont {Vijay}, \citenamefont {Pierre}, \citenamefont
  {Wilson}, \citenamefont {Metcalfe}, \citenamefont {Rigetti}, \citenamefont
  {Frunzio},\ and\ \citenamefont {Devoret}}]{Siddiqi2004}%
  \BibitemOpen
  \bibfield  {author} {\bibinfo {author} {\bibfnamefont {I.}~\bibnamefont
  {Siddiqi}}, \bibinfo {author} {\bibfnamefont {R.}~\bibnamefont {Vijay}},
  \bibinfo {author} {\bibfnamefont {F.}~\bibnamefont {Pierre}}, \bibinfo
  {author} {\bibfnamefont {C.~M.}\ \bibnamefont {Wilson}}, \bibinfo {author}
  {\bibfnamefont {M.}~\bibnamefont {Metcalfe}}, \bibinfo {author}
  {\bibfnamefont {C.}~\bibnamefont {Rigetti}}, \bibinfo {author} {\bibfnamefont
  {L.}~\bibnamefont {Frunzio}},\ and\ \bibinfo {author} {\bibfnamefont {M.~H.}\
  \bibnamefont {Devoret}},\ }\bibfield  {title} {\bibinfo {title} {{RF}-driven
  {J}osephson bifurcation amplifier for quantum measurement},\ }\href
  {https://doi.org/10.1103/PhysRevLett.93.207002} {\bibfield  {journal}
  {\bibinfo  {journal} {Phys. Rev. Lett.}\ }\textbf {\bibinfo {volume} {93}},\
  \bibinfo {pages} {207002} (\bibinfo {year} {2004})}\BibitemShut {NoStop}%
\bibitem [{\citenamefont {Vijay}\ \emph {et~al.}(2009)\citenamefont {Vijay},
  \citenamefont {Devoret},\ and\ \citenamefont {Siddiqi}}]{Vijay2009}%
  \BibitemOpen
  \bibfield  {author} {\bibinfo {author} {\bibfnamefont {R.}~\bibnamefont
  {Vijay}}, \bibinfo {author} {\bibfnamefont {M.~H.}\ \bibnamefont {Devoret}},\
  and\ \bibinfo {author} {\bibfnamefont {I.}~\bibnamefont {Siddiqi}},\
  }\bibfield  {title} {\bibinfo {title} {Invited review article: The
  {J}osephson bifurcation amplifier},\ }\href
  {https://doi.org/10.1063/1.3224703} {\bibfield  {journal} {\bibinfo
  {journal} {Rev. Sci. Instrum.}\ }\textbf {\bibinfo {volume} {80}},\ \bibinfo
  {pages} {111101} (\bibinfo {year} {2009})}\BibitemShut {NoStop}%
\bibitem [{\citenamefont {Puri}\ \emph {et~al.}(2017)\citenamefont {Puri},
  \citenamefont {Andersen}, \citenamefont {Grimsmo},\ and\ \citenamefont
  {Blais}}]{Puri2017}%
  \BibitemOpen
  \bibfield  {author} {\bibinfo {author} {\bibfnamefont {S.}~\bibnamefont
  {Puri}}, \bibinfo {author} {\bibfnamefont {C.~K.}\ \bibnamefont {Andersen}},
  \bibinfo {author} {\bibfnamefont {A.~L.}\ \bibnamefont {Grimsmo}},\ and\
  \bibinfo {author} {\bibfnamefont {A.}~\bibnamefont {Blais}},\ }\bibfield
  {title} {\bibinfo {title} {Quantum annealing with all-to-all connected
  nonlinear oscillators},\ }\href {https://doi.org/10.1038/ncomms15785}
  {\bibfield  {journal} {\bibinfo  {journal} {Nat. Commun.}\ }\textbf {\bibinfo
  {volume} {8}},\ \bibinfo {pages} {15785} (\bibinfo {year}
  {2017})}\BibitemShut {NoStop}%
\bibitem [{\citenamefont {Goto}(2016)}]{Goto2016}%
  \BibitemOpen
  \bibfield  {author} {\bibinfo {author} {\bibfnamefont {H.}~\bibnamefont
  {Goto}},\ }\bibfield  {title} {\bibinfo {title} {Bifurcation-based adiabatic
  quantum computation with a nonlinear oscillator network},\ }\href
  {https://doi.org/10.1038/srep21686} {\bibfield  {journal} {\bibinfo
  {journal} {Sci. Rep.}\ }\textbf {\bibinfo {volume} {6}},\ \bibinfo {pages}
  {21686} (\bibinfo {year} {2016})}\BibitemShut {NoStop}%
\bibitem [{\citenamefont {Lescanne}\ \emph {et~al.}(2020)\citenamefont
  {Lescanne}, \citenamefont {Villiers}, \citenamefont {Peronnin}, \citenamefont
  {Sarlette}, \citenamefont {Delbecq}, \citenamefont {Huard}, \citenamefont
  {Kontos}, \citenamefont {Mirrahimi},\ and\ \citenamefont
  {Leghtas}}]{Lescanne2020}%
  \BibitemOpen
  \bibfield  {author} {\bibinfo {author} {\bibfnamefont {R.}~\bibnamefont
  {Lescanne}}, \bibinfo {author} {\bibfnamefont {M.}~\bibnamefont {Villiers}},
  \bibinfo {author} {\bibfnamefont {T.}~\bibnamefont {Peronnin}}, \bibinfo
  {author} {\bibfnamefont {A.}~\bibnamefont {Sarlette}}, \bibinfo {author}
  {\bibfnamefont {M.}~\bibnamefont {Delbecq}}, \bibinfo {author} {\bibfnamefont
  {B.}~\bibnamefont {Huard}}, \bibinfo {author} {\bibfnamefont
  {T.}~\bibnamefont {Kontos}}, \bibinfo {author} {\bibfnamefont
  {M.}~\bibnamefont {Mirrahimi}},\ and\ \bibinfo {author} {\bibfnamefont
  {Z.}~\bibnamefont {Leghtas}},\ }\bibfield  {title} {\bibinfo {title}
  {Exponential suppression of bit-flips in a qubit encoded in an oscillator},\
  }\href {https://doi.org/10.1038/s41567-020-0824-x} {\bibfield  {journal}
  {\bibinfo  {journal} {Nat. Phys.}\ }\textbf {\bibinfo {volume} {16}},\
  \bibinfo {pages} {509} (\bibinfo {year} {2020})}\BibitemShut {NoStop}%
\bibitem [{\citenamefont {Berdou}\ \emph {et~al.}(2023)\citenamefont {Berdou},
  \citenamefont {Murani}, \citenamefont {R{\'e}glade}, \citenamefont {Smith},
  \citenamefont {Villiers}, \citenamefont {Palomo}, \citenamefont {Rosticher},
  \citenamefont {Denis}, \citenamefont {Morfin}, \citenamefont {Delbecq},
  \citenamefont {Kontos}, \citenamefont {Pankratova}, \citenamefont
  {Rautschke}, \citenamefont {Peronnin}, \citenamefont {Sellem}, \citenamefont
  {Rouchon}, \citenamefont {Sarlette}, \citenamefont {Mirrahimi}, \citenamefont
  {Campagne-Ibarcq}, \citenamefont {Jezouin}, \citenamefont {Lescanne},\ and\
  \citenamefont {Leghtas}}]{Berdou2023}%
  \BibitemOpen
  \bibfield  {author} {\bibinfo {author} {\bibfnamefont {C.}~\bibnamefont
  {Berdou}}, \bibinfo {author} {\bibfnamefont {A.}~\bibnamefont {Murani}},
  \bibinfo {author} {\bibfnamefont {U.}~\bibnamefont {R{\'e}glade}}, \bibinfo
  {author} {\bibfnamefont {W.~C.}\ \bibnamefont {Smith}}, \bibinfo {author}
  {\bibfnamefont {M.}~\bibnamefont {Villiers}}, \bibinfo {author}
  {\bibfnamefont {J.}~\bibnamefont {Palomo}}, \bibinfo {author} {\bibfnamefont
  {M.}~\bibnamefont {Rosticher}}, \bibinfo {author} {\bibfnamefont
  {A.}~\bibnamefont {Denis}}, \bibinfo {author} {\bibfnamefont
  {P.}~\bibnamefont {Morfin}}, \bibinfo {author} {\bibfnamefont
  {M.}~\bibnamefont {Delbecq}}, \bibinfo {author} {\bibfnamefont
  {T.}~\bibnamefont {Kontos}}, \bibinfo {author} {\bibfnamefont
  {N.}~\bibnamefont {Pankratova}}, \bibinfo {author} {\bibfnamefont
  {F.}~\bibnamefont {Rautschke}}, \bibinfo {author} {\bibfnamefont
  {T.}~\bibnamefont {Peronnin}}, \bibinfo {author} {\bibfnamefont {L.-A.}\
  \bibnamefont {Sellem}}, \bibinfo {author} {\bibfnamefont {P.}~\bibnamefont
  {Rouchon}}, \bibinfo {author} {\bibfnamefont {A.}~\bibnamefont {Sarlette}},
  \bibinfo {author} {\bibfnamefont {M.}~\bibnamefont {Mirrahimi}}, \bibinfo
  {author} {\bibfnamefont {P.}~\bibnamefont {Campagne-Ibarcq}}, \bibinfo
  {author} {\bibfnamefont {S.}~\bibnamefont {Jezouin}}, \bibinfo {author}
  {\bibfnamefont {R.}~\bibnamefont {Lescanne}},\ and\ \bibinfo {author}
  {\bibfnamefont {Z.}~\bibnamefont {Leghtas}},\ }\bibfield  {title} {\bibinfo
  {title} {One hundred second bit-flip time in a two-photon dissipative
  oscillator},\ }\href {https://doi.org/10.1103/PRXQuantum.4.020350} {\bibfield
   {journal} {\bibinfo  {journal} {PRX Quantum}\ }\textbf {\bibinfo {volume}
  {4}},\ \bibinfo {pages} {020350} (\bibinfo {year} {2023})}\BibitemShut
  {NoStop}%
\bibitem [{\citenamefont {Frattini}\ \emph {et~al.}(2024)\citenamefont
  {Frattini}, \citenamefont {Corti{\~n}as}, \citenamefont {Venkatraman},
  \citenamefont {Xiao}, \citenamefont {Su}, \citenamefont {Lei}, \citenamefont
  {Chapman}, \citenamefont {Joshi}, \citenamefont {Girvin}, \citenamefont
  {Schoelkopf}, \citenamefont {Puri},\ and\ \citenamefont
  {Devoret}}]{Frattini2024}%
  \BibitemOpen
  \bibfield  {author} {\bibinfo {author} {\bibfnamefont {N.~E.}\ \bibnamefont
  {Frattini}}, \bibinfo {author} {\bibfnamefont {R.~G.}\ \bibnamefont
  {Corti{\~n}as}}, \bibinfo {author} {\bibfnamefont {J.}~\bibnamefont
  {Venkatraman}}, \bibinfo {author} {\bibfnamefont {X.}~\bibnamefont {Xiao}},
  \bibinfo {author} {\bibfnamefont {Q.}~\bibnamefont {Su}}, \bibinfo {author}
  {\bibfnamefont {C.~U.}\ \bibnamefont {Lei}}, \bibinfo {author} {\bibfnamefont
  {B.~J.}\ \bibnamefont {Chapman}}, \bibinfo {author} {\bibfnamefont {V.~R.}\
  \bibnamefont {Joshi}}, \bibinfo {author} {\bibfnamefont {S.~M.}\ \bibnamefont
  {Girvin}}, \bibinfo {author} {\bibfnamefont {R.~J.}\ \bibnamefont
  {Schoelkopf}}, \bibinfo {author} {\bibfnamefont {S.}~\bibnamefont {Puri}},\
  and\ \bibinfo {author} {\bibfnamefont {M.~H.}\ \bibnamefont {Devoret}},\
  }\bibfield  {title} {\bibinfo {title} {Observation of pairwise level
  degeneracies and the quantum regime of the {A}rrhenius law in a double-well
  parametric oscillator},\ }\href {https://doi.org/10.1103/PhysRevX.14.031040}
  {\bibfield  {journal} {\bibinfo  {journal} {Phys. Rev. X}\ }\textbf {\bibinfo
  {volume} {14}},\ \bibinfo {pages} {031040} (\bibinfo {year}
  {2024})}\BibitemShut {NoStop}%
\bibitem [{\citenamefont {R{\'e}glade}\ \emph {et~al.}(2024)\citenamefont
  {R{\'e}glade}, \citenamefont {Bocquet}, \citenamefont {Gautier},
  \citenamefont {Cohen}, \citenamefont {Marquet}, \citenamefont {Albertinale},
  \citenamefont {Pankratova}, \citenamefont {Hall{\'e}n}, \citenamefont
  {Rautschke}, \citenamefont {Sellem}, \citenamefont {Rouchon}, \citenamefont
  {Sarlette}, \citenamefont {Mirrahimi}, \citenamefont {Campagne-Ibarcq},
  \citenamefont {Lescanne}, \citenamefont {Jezouin},\ and\ \citenamefont
  {Leghtas}}]{Reglade2024}%
  \BibitemOpen
  \bibfield  {author} {\bibinfo {author} {\bibfnamefont {U.}~\bibnamefont
  {R{\'e}glade}}, \bibinfo {author} {\bibfnamefont {A.}~\bibnamefont
  {Bocquet}}, \bibinfo {author} {\bibfnamefont {R.}~\bibnamefont {Gautier}},
  \bibinfo {author} {\bibfnamefont {J.}~\bibnamefont {Cohen}}, \bibinfo
  {author} {\bibfnamefont {A.}~\bibnamefont {Marquet}}, \bibinfo {author}
  {\bibfnamefont {E.}~\bibnamefont {Albertinale}}, \bibinfo {author}
  {\bibfnamefont {N.}~\bibnamefont {Pankratova}}, \bibinfo {author}
  {\bibfnamefont {M.}~\bibnamefont {Hall{\'e}n}}, \bibinfo {author}
  {\bibfnamefont {F.}~\bibnamefont {Rautschke}}, \bibinfo {author}
  {\bibfnamefont {L.-A.}\ \bibnamefont {Sellem}}, \bibinfo {author}
  {\bibfnamefont {P.}~\bibnamefont {Rouchon}}, \bibinfo {author} {\bibfnamefont
  {A.}~\bibnamefont {Sarlette}}, \bibinfo {author} {\bibfnamefont
  {M.}~\bibnamefont {Mirrahimi}}, \bibinfo {author} {\bibfnamefont
  {P.}~\bibnamefont {Campagne-Ibarcq}}, \bibinfo {author} {\bibfnamefont
  {R.}~\bibnamefont {Lescanne}}, \bibinfo {author} {\bibfnamefont
  {S.}~\bibnamefont {Jezouin}},\ and\ \bibinfo {author} {\bibfnamefont
  {Z.}~\bibnamefont {Leghtas}},\ }\bibfield  {title} {\bibinfo {title} {Quantum
  control of a cat qubit with bit-flip times exceeding ten seconds},\ }\href
  {https://doi.org/10.1038/s41586-024-07294-3} {\bibfield  {journal} {\bibinfo
  {journal} {Nature}\ }\textbf {\bibinfo {volume} {629}},\ \bibinfo {pages}
  {778} (\bibinfo {year} {2024})}\BibitemShut {NoStop}%
\bibitem [{\citenamefont {Margiani}\ \emph {et~al.}(2025)\citenamefont
  {Margiani}, \citenamefont {Ameye}, \citenamefont {Zilberberg},\ and\
  \citenamefont {Eichler}}]{Margiani2025}%
  \BibitemOpen
  \bibfield  {author} {\bibinfo {author} {\bibfnamefont {G.}~\bibnamefont
  {Margiani}}, \bibinfo {author} {\bibfnamefont {O.}~\bibnamefont {Ameye}},
  \bibinfo {author} {\bibfnamefont {O.}~\bibnamefont {Zilberberg}},\ and\
  \bibinfo {author} {\bibfnamefont {A.}~\bibnamefont {Eichler}},\ }\bibfield
  {title} {\bibinfo {title} {Three strongly coupled {K}err parametric
  oscillators forming a {B}oltzmann machine},\ }\href
  {https://doi.org/10.1103/npp4-b1xb} {\bibfield  {journal} {\bibinfo
  {journal} {Phys. Rev. Lett.}\ }\textbf {\bibinfo {volume} {135}},\ \bibinfo
  {pages} {097201} (\bibinfo {year} {2025})}\BibitemShut {NoStop}%
\bibitem [{\citenamefont {Freidlin}\ and\ \citenamefont
  {Wentzell}(2012)}]{Freidlin2012}%
  \BibitemOpen
  \bibfield  {author} {\bibinfo {author} {\bibfnamefont {M.~I.}\ \bibnamefont
  {Freidlin}}\ and\ \bibinfo {author} {\bibfnamefont {A.~D.}\ \bibnamefont
  {Wentzell}},\ }\href {https://doi.org/10.1007/978-3-642-25847-3} {\emph
  {\bibinfo {title} {Random Perturbations of Dynamical Systems}}},\ \bibinfo
  {edition} {3rd}\ ed.,\ \bibinfo {series} {Grundlehren der mathematischen
  Wissenschaften}, Vol.\ \bibinfo {volume} {260}\ (\bibinfo  {publisher}
  {Springer},\ \bibinfo {year} {2012})\BibitemShut {NoStop}%
\bibitem [{\citenamefont {Graham}\ and\ \citenamefont
  {T{\'e}l}(1984)}]{Graham1984}%
  \BibitemOpen
  \bibfield  {author} {\bibinfo {author} {\bibfnamefont {R.}~\bibnamefont
  {Graham}}\ and\ \bibinfo {author} {\bibfnamefont {T.}~\bibnamefont
  {T{\'e}l}},\ }\bibfield  {title} {\bibinfo {title} {Existence of a potential
  for dissipative dynamical systems},\ }\href
  {https://doi.org/10.1103/PhysRevLett.52.9} {\bibfield  {journal} {\bibinfo
  {journal} {Phys. Rev. Lett.}\ }\textbf {\bibinfo {volume} {52}},\ \bibinfo
  {pages} {9} (\bibinfo {year} {1984})}\BibitemShut {NoStop}%
\bibitem [{\citenamefont {Graham}\ and\ \citenamefont
  {T{\'e}l}(1986)}]{Graham1986}%
  \BibitemOpen
  \bibfield  {author} {\bibinfo {author} {\bibfnamefont {R.}~\bibnamefont
  {Graham}}\ and\ \bibinfo {author} {\bibfnamefont {T.}~\bibnamefont
  {T{\'e}l}},\ }\bibfield  {title} {\bibinfo {title} {Nonequilibrium potential
  for coexisting attractors},\ }\href
  {https://doi.org/10.1103/PhysRevA.33.1322} {\bibfield  {journal} {\bibinfo
  {journal} {Phys. Rev. A}\ }\textbf {\bibinfo {volume} {33}},\ \bibinfo
  {pages} {1322} (\bibinfo {year} {1986})},\ \bibinfo {note} {erratum: Phys.
  Rev. A 38, 5944 (1988), doi:10.1103/PhysRevA.38.5944}\BibitemShut {NoStop}%
\bibitem [{\citenamefont {Graham}(1989)}]{Graham1989}%
  \BibitemOpen
  \bibfield  {author} {\bibinfo {author} {\bibfnamefont {R.}~\bibnamefont
  {Graham}},\ }\bibfield  {title} {\bibinfo {title} {Macroscopic potentials,
  bifurcations and noise in dissipative systems},\ }in\ \href
  {https://doi.org/10.1017/CBO9780511897818.009} {\emph {\bibinfo {booktitle}
  {Noise in Nonlinear Dynamical Systems}}},\ \bibinfo {editor} {edited by\
  \bibinfo {editor} {\bibfnamefont {F.}~\bibnamefont {Moss}}\ and\ \bibinfo
  {editor} {\bibfnamefont {P.~V.~E.}\ \bibnamefont {McClintock}}}\ (\bibinfo
  {publisher} {Cambridge University Press},\ \bibinfo {year} {1989})\ pp.\
  \bibinfo {pages} {225--278}\BibitemShut {NoStop}%
\bibitem [{\citenamefont {Maier}\ and\ \citenamefont
  {Stein}(1997)}]{MaierStein1997}%
  \BibitemOpen
  \bibfield  {author} {\bibinfo {author} {\bibfnamefont {R.~S.}\ \bibnamefont
  {Maier}}\ and\ \bibinfo {author} {\bibfnamefont {D.~L.}\ \bibnamefont
  {Stein}},\ }\bibfield  {title} {\bibinfo {title} {Limiting exit location
  distributions in the stochastic exit problem},\ }\href
  {https://doi.org/10.1137/S0036139994271753} {\bibfield  {journal} {\bibinfo
  {journal} {SIAM J. Appl. Math.}\ }\textbf {\bibinfo {volume} {57}},\ \bibinfo
  {pages} {752} (\bibinfo {year} {1997})}\BibitemShut {NoStop}%
\bibitem [{\citenamefont {H{\"a}nggi}\ \emph {et~al.}(1990)\citenamefont
  {H{\"a}nggi}, \citenamefont {Talkner},\ and\ \citenamefont
  {Borkovec}}]{Hanggi1990}%
  \BibitemOpen
  \bibfield  {author} {\bibinfo {author} {\bibfnamefont {P.}~\bibnamefont
  {H{\"a}nggi}}, \bibinfo {author} {\bibfnamefont {P.}~\bibnamefont
  {Talkner}},\ and\ \bibinfo {author} {\bibfnamefont {M.}~\bibnamefont
  {Borkovec}},\ }\bibfield  {title} {\bibinfo {title} {Reaction-rate theory:
  fifty years after {K}ramers},\ }\href
  {https://doi.org/10.1103/RevModPhys.62.251} {\bibfield  {journal} {\bibinfo
  {journal} {Rev. Mod. Phys.}\ }\textbf {\bibinfo {volume} {62}},\ \bibinfo
  {pages} {251} (\bibinfo {year} {1990})}\BibitemShut {NoStop}%
\bibitem [{\citenamefont {Polkovnikov}(2010)}]{Polkovnikov2010}%
  \BibitemOpen
  \bibfield  {author} {\bibinfo {author} {\bibfnamefont {A.}~\bibnamefont
  {Polkovnikov}},\ }\bibfield  {title} {\bibinfo {title} {Phase space
  representation of quantum dynamics},\ }\href
  {https://doi.org/10.1016/j.aop.2010.02.006} {\bibfield  {journal} {\bibinfo
  {journal} {Ann. Phys.}\ }\textbf {\bibinfo {volume} {325}},\ \bibinfo {pages}
  {1790} (\bibinfo {year} {2010})}\BibitemShut {NoStop}%
\bibitem [{\citenamefont {Risken}(1996)}]{Risken1996}%
  \BibitemOpen
  \bibfield  {author} {\bibinfo {author} {\bibfnamefont {H.}~\bibnamefont
  {Risken}},\ }\href {https://doi.org/10.1007/978-3-642-61544-3} {\emph
  {\bibinfo {title} {The {F}okker-{P}lanck Equation: {M}ethods of Solution and
  Applications}}},\ \bibinfo {edition} {2nd}\ ed.,\ \bibinfo {series} {Springer
  Series in Synergetics}, Vol.~\bibinfo {volume} {18}\ (\bibinfo  {publisher}
  {Springer},\ \bibinfo {year} {1996})\BibitemShut {NoStop}%
\bibitem [{\citenamefont {Polkovnikov}(2003)}]{Polkovnikov2003}%
  \BibitemOpen
  \bibfield  {author} {\bibinfo {author} {\bibfnamefont {A.}~\bibnamefont
  {Polkovnikov}},\ }\bibfield  {title} {\bibinfo {title} {Quantum corrections
  to the dynamics of interacting bosons: Beyond the truncated {W}igner
  approximation},\ }\href {https://doi.org/10.1103/PhysRevA.68.053604}
  {\bibfield  {journal} {\bibinfo  {journal} {Phys. Rev. A}\ }\textbf {\bibinfo
  {volume} {68}},\ \bibinfo {pages} {053604} (\bibinfo {year}
  {2003})}\BibitemShut {NoStop}%
\bibitem [{\citenamefont {Ivanov}\ and\ \citenamefont
  {Breuer}(2017)}]{Ivanov2017}%
  \BibitemOpen
  \bibfield  {author} {\bibinfo {author} {\bibfnamefont {A.}~\bibnamefont
  {Ivanov}}\ and\ \bibinfo {author} {\bibfnamefont {H.-P.}\ \bibnamefont
  {Breuer}},\ }\bibfield  {title} {\bibinfo {title} {Quantum corrections of the
  truncated {W}igner approximation applied to an exciton transport model},\
  }\href {https://doi.org/10.1103/PhysRevE.95.042115} {\bibfield  {journal}
  {\bibinfo  {journal} {Phys. Rev. E}\ }\textbf {\bibinfo {volume} {95}},\
  \bibinfo {pages} {042115} (\bibinfo {year} {2017})}\BibitemShut {NoStop}%
\bibitem [{\citenamefont {Plimak}\ \emph {et~al.}(2001)\citenamefont {Plimak},
  \citenamefont {Olsen}, \citenamefont {Fleischhauer},\ and\ \citenamefont
  {Collett}}]{Plimak2001}%
  \BibitemOpen
  \bibfield  {author} {\bibinfo {author} {\bibfnamefont {L.~I.}\ \bibnamefont
  {Plimak}}, \bibinfo {author} {\bibfnamefont {M.~K.}\ \bibnamefont {Olsen}},
  \bibinfo {author} {\bibfnamefont {M.}~\bibnamefont {Fleischhauer}},\ and\
  \bibinfo {author} {\bibfnamefont {M.~J.}\ \bibnamefont {Collett}},\
  }\bibfield  {title} {\bibinfo {title} {Beyond the {F}okker--{P}lanck
  equation: Stochastic simulation of complete {W}igner representation for the
  optical parametric oscillator},\ }\href
  {https://doi.org/10.1209/epl/i2001-00529-8} {\bibfield  {journal} {\bibinfo
  {journal} {Europhys. Lett.}\ }\textbf {\bibinfo {volume} {56}},\ \bibinfo
  {pages} {372} (\bibinfo {year} {2001})}\BibitemShut {NoStop}%
\bibitem [{\citenamefont {Drummond}(2017)}]{Drummond2017}%
  \BibitemOpen
  \bibfield  {author} {\bibinfo {author} {\bibfnamefont {P.~D.}\ \bibnamefont
  {Drummond}},\ }\bibfield  {title} {\bibinfo {title} {Higher-order stochastic
  differential equations and the positive {W}igner function},\ }\href
  {https://doi.org/10.1103/PhysRevA.96.062104} {\bibfield  {journal} {\bibinfo
  {journal} {Phys. Rev. A}\ }\textbf {\bibinfo {volume} {96}},\ \bibinfo
  {pages} {062104} (\bibinfo {year} {2017})}\BibitemShut {NoStop}%
\bibitem [{\citenamefont {Deuar}\ \emph {et~al.}(2021)\citenamefont {Deuar},
  \citenamefont {Ferrier}, \citenamefont {Matuszewski}, \citenamefont {Orso},\
  and\ \citenamefont {Szyma{\'n}ska}}]{Deuar2021}%
  \BibitemOpen
  \bibfield  {author} {\bibinfo {author} {\bibfnamefont {P.}~\bibnamefont
  {Deuar}}, \bibinfo {author} {\bibfnamefont {A.}~\bibnamefont {Ferrier}},
  \bibinfo {author} {\bibfnamefont {M.}~\bibnamefont {Matuszewski}}, \bibinfo
  {author} {\bibfnamefont {G.}~\bibnamefont {Orso}},\ and\ \bibinfo {author}
  {\bibfnamefont {M.~H.}\ \bibnamefont {Szyma{\'n}ska}},\ }\bibfield  {title}
  {\bibinfo {title} {Fully quantum scalable description of driven-dissipative
  lattice models},\ }\href {https://doi.org/10.1103/PRXQuantum.2.010319}
  {\bibfield  {journal} {\bibinfo  {journal} {PRX Quantum}\ }\textbf {\bibinfo
  {volume} {2}},\ \bibinfo {pages} {010319} (\bibinfo {year}
  {2021})}\BibitemShut {NoStop}%
\bibitem [{\citenamefont {H{\"a}nggi}\ \emph {et~al.}(1984)\citenamefont
  {H{\"a}nggi}, \citenamefont {Grabert}, \citenamefont {Talkner},\ and\
  \citenamefont {Thomas}}]{Hanggi1984}%
  \BibitemOpen
  \bibfield  {author} {\bibinfo {author} {\bibfnamefont {P.}~\bibnamefont
  {H{\"a}nggi}}, \bibinfo {author} {\bibfnamefont {H.}~\bibnamefont {Grabert}},
  \bibinfo {author} {\bibfnamefont {P.}~\bibnamefont {Talkner}},\ and\ \bibinfo
  {author} {\bibfnamefont {H.}~\bibnamefont {Thomas}},\ }\bibfield  {title}
  {\bibinfo {title} {Bistable systems: Master equation versus {F}okker-{P}lanck
  modeling},\ }\href {https://doi.org/10.1103/PhysRevA.29.371} {\bibfield
  {journal} {\bibinfo  {journal} {Phys. Rev. A}\ }\textbf {\bibinfo {volume}
  {29}},\ \bibinfo {pages} {371} (\bibinfo {year} {1984})}\BibitemShut
  {NoStop}%
\bibitem [{\citenamefont {Keizer}(1987)}]{Keizer1987}%
  \BibitemOpen
  \bibfield  {author} {\bibinfo {author} {\bibfnamefont {J.}~\bibnamefont
  {Keizer}},\ }\href {https://doi.org/10.1007/978-1-4612-1054-2} {\emph
  {\bibinfo {title} {Statistical Thermodynamics of Nonequilibrium Processes}}}\
  (\bibinfo  {publisher} {Springer},\ \bibinfo {address} {New York},\ \bibinfo
  {year} {1987})\BibitemShut {NoStop}%
\bibitem [{\citenamefont {Vellela}\ and\ \citenamefont
  {Qian}(2007)}]{Vellela2007}%
  \BibitemOpen
  \bibfield  {author} {\bibinfo {author} {\bibfnamefont {M.}~\bibnamefont
  {Vellela}}\ and\ \bibinfo {author} {\bibfnamefont {H.}~\bibnamefont {Qian}},\
  }\bibfield  {title} {\bibinfo {title} {A quasistationary analysis of a
  stochastic chemical reaction: {K}eizer's paradox},\ }\href
  {https://doi.org/10.1007/s11538-006-9188-3} {\bibfield  {journal} {\bibinfo
  {journal} {Bull. Math. Biol.}\ }\textbf {\bibinfo {volume} {69}},\ \bibinfo
  {pages} {1727} (\bibinfo {year} {2007})}\BibitemShut {NoStop}%
\bibitem [{\citenamefont {Vellela}\ and\ \citenamefont
  {Qian}(2009)}]{Vellela2009}%
  \BibitemOpen
  \bibfield  {author} {\bibinfo {author} {\bibfnamefont {M.}~\bibnamefont
  {Vellela}}\ and\ \bibinfo {author} {\bibfnamefont {H.}~\bibnamefont {Qian}},\
  }\bibfield  {title} {\bibinfo {title} {Stochastic dynamics and
  non-equilibrium thermodynamics of a bistable chemical system: the
  {S}chl{\"o}gl model revisited},\ }\href
  {https://doi.org/10.1098/rsif.2008.0476} {\bibfield  {journal} {\bibinfo
  {journal} {J. R. Soc. Interface}\ }\textbf {\bibinfo {volume} {6}},\ \bibinfo
  {pages} {925} (\bibinfo {year} {2009})}\BibitemShut {NoStop}%
\bibitem [{\citenamefont {Zhou}\ and\ \citenamefont {Qian}(2011)}]{Zhou2011}%
  \BibitemOpen
  \bibfield  {author} {\bibinfo {author} {\bibfnamefont {D.}~\bibnamefont
  {Zhou}}\ and\ \bibinfo {author} {\bibfnamefont {H.}~\bibnamefont {Qian}},\
  }\bibfield  {title} {\bibinfo {title} {Fixation, transient landscape, and
  diffusion dilemma in stochastic evolutionary game dynamics},\ }\href
  {https://doi.org/10.1103/PhysRevE.84.031907} {\bibfield  {journal} {\bibinfo
  {journal} {Phys. Rev. E}\ }\textbf {\bibinfo {volume} {84}},\ \bibinfo
  {pages} {031907} (\bibinfo {year} {2011})}\BibitemShut {NoStop}%
\bibitem [{\citenamefont {Roberts}\ \emph {et~al.}(2026)\citenamefont
  {Roberts}, \citenamefont {McCourt}, \citenamefont {Massarelli}, \citenamefont
  {Rothschild},\ and\ \citenamefont {Freitas}}]{Roberts2026}%
  \BibitemOpen
  \bibfield  {author} {\bibinfo {author} {\bibfnamefont {D.}~\bibnamefont
  {Roberts}}, \bibinfo {author} {\bibfnamefont {T.}~\bibnamefont {McCourt}},
  \bibinfo {author} {\bibfnamefont {G.}~\bibnamefont {Massarelli}}, \bibinfo
  {author} {\bibfnamefont {J.}~\bibnamefont {Rothschild}},\ and\ \bibinfo
  {author} {\bibfnamefont {N.}~\bibnamefont {Freitas}},\ }\bibfield  {title}
  {\bibinfo {title} {Improved diffusive approximation of {M}arkov jump
  processes close to equilibrium},\ }\href {https://doi.org/10.1103/dw4d-yj8c}
  {\bibfield  {journal} {\bibinfo  {journal} {Phys. Rev. Research}\ }\textbf
  {\bibinfo {volume} {8}},\ \bibinfo {pages} {013161} (\bibinfo {year}
  {2026})}\BibitemShut {NoStop}%
\bibitem [{\citenamefont {Doering}\ \emph {et~al.}(2005)\citenamefont
  {Doering}, \citenamefont {Sargsyan},\ and\ \citenamefont
  {Sander}}]{Doering2005}%
  \BibitemOpen
  \bibfield  {author} {\bibinfo {author} {\bibfnamefont {C.~R.}\ \bibnamefont
  {Doering}}, \bibinfo {author} {\bibfnamefont {K.~V.}\ \bibnamefont
  {Sargsyan}},\ and\ \bibinfo {author} {\bibfnamefont {L.~M.}\ \bibnamefont
  {Sander}},\ }\bibfield  {title} {\bibinfo {title} {Extinction times for
  birth-death processes: Exact results, continuum asymptotics, and the failure
  of the {F}okker--{P}lanck approximation},\ }\href
  {https://doi.org/10.1137/030602800} {\bibfield  {journal} {\bibinfo
  {journal} {Multiscale Model. Simul.}\ }\textbf {\bibinfo {volume} {3}},\
  \bibinfo {pages} {283} (\bibinfo {year} {2005})}\BibitemShut {NoStop}%
\bibitem [{\citenamefont {Assaf}\ and\ \citenamefont
  {Meerson}(2017)}]{Assaf2017}%
  \BibitemOpen
  \bibfield  {author} {\bibinfo {author} {\bibfnamefont {M.}~\bibnamefont
  {Assaf}}\ and\ \bibinfo {author} {\bibfnamefont {B.}~\bibnamefont
  {Meerson}},\ }\bibfield  {title} {\bibinfo {title} {{WKB} theory of large
  deviations in stochastic populations},\ }\href
  {https://doi.org/10.1088/1751-8121/aa669a} {\bibfield  {journal} {\bibinfo
  {journal} {J. Phys. A: Math. Theor.}\ }\textbf {\bibinfo {volume} {50}},\
  \bibinfo {pages} {263001} (\bibinfo {year} {2017})}\BibitemShut {NoStop}%
\bibitem [{\citenamefont {Billings}\ \emph {et~al.}(2008)\citenamefont
  {Billings}, \citenamefont {Dykman},\ and\ \citenamefont
  {Schwartz}}]{Billings2008}%
  \BibitemOpen
  \bibfield  {author} {\bibinfo {author} {\bibfnamefont {L.}~\bibnamefont
  {Billings}}, \bibinfo {author} {\bibfnamefont {M.~I.}\ \bibnamefont
  {Dykman}},\ and\ \bibinfo {author} {\bibfnamefont {I.~B.}\ \bibnamefont
  {Schwartz}},\ }\bibfield  {title} {\bibinfo {title} {Thermally activated
  switching in the presence of non-{G}aussian noise},\ }\href
  {https://doi.org/10.1103/PhysRevE.78.051122} {\bibfield  {journal} {\bibinfo
  {journal} {Phys. Rev. E}\ }\textbf {\bibinfo {volume} {78}},\ \bibinfo
  {pages} {051122} (\bibinfo {year} {2008})}\BibitemShut {NoStop}%
\bibitem [{\citenamefont {Billings}\ \emph {et~al.}(2010)\citenamefont
  {Billings}, \citenamefont {Schwartz}, \citenamefont {McCrary}, \citenamefont
  {Korotkov},\ and\ \citenamefont {Dykman}}]{Billings2010}%
  \BibitemOpen
  \bibfield  {author} {\bibinfo {author} {\bibfnamefont {L.}~\bibnamefont
  {Billings}}, \bibinfo {author} {\bibfnamefont {I.~B.}\ \bibnamefont
  {Schwartz}}, \bibinfo {author} {\bibfnamefont {M.}~\bibnamefont {McCrary}},
  \bibinfo {author} {\bibfnamefont {A.~N.}\ \bibnamefont {Korotkov}},\ and\
  \bibinfo {author} {\bibfnamefont {M.~I.}\ \bibnamefont {Dykman}},\ }\bibfield
   {title} {\bibinfo {title} {Switching exponent scaling near bifurcation
  points for non-{G}aussian noise},\ }\href
  {https://doi.org/10.1103/PhysRevLett.104.140601} {\bibfield  {journal}
  {\bibinfo  {journal} {Phys. Rev. Lett.}\ }\textbf {\bibinfo {volume} {104}},\
  \bibinfo {pages} {140601} (\bibinfo {year} {2010})}\BibitemShut {NoStop}%
\bibitem [{\citenamefont {Dykman}(2010)}]{Dykman2010}%
  \BibitemOpen
  \bibfield  {author} {\bibinfo {author} {\bibfnamefont {M.~I.}\ \bibnamefont
  {Dykman}},\ }\bibfield  {title} {\bibinfo {title} {Poisson-noise-induced
  escape from a metastable state},\ }\href
  {https://doi.org/10.1103/PhysRevE.81.051124} {\bibfield  {journal} {\bibinfo
  {journal} {Phys. Rev. E}\ }\textbf {\bibinfo {volume} {81}},\ \bibinfo
  {pages} {051124} (\bibinfo {year} {2010})}\BibitemShut {NoStop}%
\bibitem [{\citenamefont {Vogel}\ and\ \citenamefont
  {Risken}(1988)}]{Vogel1988}%
  \BibitemOpen
  \bibfield  {author} {\bibinfo {author} {\bibfnamefont {K.}~\bibnamefont
  {Vogel}}\ and\ \bibinfo {author} {\bibfnamefont {H.}~\bibnamefont {Risken}},\
  }\bibfield  {title} {\bibinfo {title} {Quantum-tunneling rates and stationary
  solutions in dispersive optical bistability},\ }\href
  {https://doi.org/10.1103/PhysRevA.38.2409} {\bibfield  {journal} {\bibinfo
  {journal} {Phys. Rev. A}\ }\textbf {\bibinfo {volume} {38}},\ \bibinfo
  {pages} {2409} (\bibinfo {year} {1988})}\BibitemShut {NoStop}%
\bibitem [{\citenamefont {Vogel}\ and\ \citenamefont
  {Risken}(1989)}]{Vogel1989}%
  \BibitemOpen
  \bibfield  {author} {\bibinfo {author} {\bibfnamefont {K.}~\bibnamefont
  {Vogel}}\ and\ \bibinfo {author} {\bibfnamefont {H.}~\bibnamefont {Risken}},\
  }\bibfield  {title} {\bibinfo {title} {Quasiprobability distributions in
  dispersive optical bistability},\ }\href
  {https://doi.org/10.1103/PhysRevA.39.4675} {\bibfield  {journal} {\bibinfo
  {journal} {Phys. Rev. A}\ }\textbf {\bibinfo {volume} {39}},\ \bibinfo
  {pages} {4675} (\bibinfo {year} {1989})}\BibitemShut {NoStop}%
\bibitem [{\citenamefont {Vogel}\ and\ \citenamefont
  {Risken}(1990)}]{Vogel1990}%
  \BibitemOpen
  \bibfield  {author} {\bibinfo {author} {\bibfnamefont {K.}~\bibnamefont
  {Vogel}}\ and\ \bibinfo {author} {\bibfnamefont {H.}~\bibnamefont {Risken}},\
  }\bibfield  {title} {\bibinfo {title} {Dispersive optical bistability for
  large photon numbers and low cavity damping},\ }\href
  {https://doi.org/10.1103/PhysRevA.42.627} {\bibfield  {journal} {\bibinfo
  {journal} {Phys. Rev. A}\ }\textbf {\bibinfo {volume} {42}},\ \bibinfo
  {pages} {627} (\bibinfo {year} {1990})}\BibitemShut {NoStop}%
\bibitem [{\citenamefont {Risken}\ \emph {et~al.}(1987)\citenamefont {Risken},
  \citenamefont {Savage}, \citenamefont {Haake},\ and\ \citenamefont
  {Walls}}]{Risken1987}%
  \BibitemOpen
  \bibfield  {author} {\bibinfo {author} {\bibfnamefont {H.}~\bibnamefont
  {Risken}}, \bibinfo {author} {\bibfnamefont {C.}~\bibnamefont {Savage}},
  \bibinfo {author} {\bibfnamefont {F.}~\bibnamefont {Haake}},\ and\ \bibinfo
  {author} {\bibfnamefont {D.~F.}\ \bibnamefont {Walls}},\ }\bibfield  {title}
  {\bibinfo {title} {Quantum tunneling in dispersive optical bistability},\
  }\href {https://doi.org/10.1103/PhysRevA.35.1729} {\bibfield  {journal}
  {\bibinfo  {journal} {Phys. Rev. A}\ }\textbf {\bibinfo {volume} {35}},\
  \bibinfo {pages} {1729} (\bibinfo {year} {1987})}\BibitemShut {NoStop}%
\bibitem [{\citenamefont {Risken}\ and\ \citenamefont
  {Vogel}(1988)}]{Risken1988}%
  \BibitemOpen
  \bibfield  {author} {\bibinfo {author} {\bibfnamefont {H.}~\bibnamefont
  {Risken}}\ and\ \bibinfo {author} {\bibfnamefont {K.}~\bibnamefont {Vogel}},\
  }\bibfield  {title} {\bibinfo {title} {Quantum tunneling rates in dispersive
  optical bistability for low cavity damping},\ }\href
  {https://doi.org/10.1103/PhysRevA.38.1349} {\bibfield  {journal} {\bibinfo
  {journal} {Phys. Rev. A}\ }\textbf {\bibinfo {volume} {38}},\ \bibinfo
  {pages} {1349} (\bibinfo {year} {1988})}\BibitemShut {NoStop}%
\bibitem [{\citenamefont {Drummond}\ and\ \citenamefont
  {Kinsler}(1989)}]{Drummond1989}%
  \BibitemOpen
  \bibfield  {author} {\bibinfo {author} {\bibfnamefont {P.~D.}\ \bibnamefont
  {Drummond}}\ and\ \bibinfo {author} {\bibfnamefont {P.}~\bibnamefont
  {Kinsler}},\ }\bibfield  {title} {\bibinfo {title} {Quantum tunneling and
  thermal activation in the parametric oscillator},\ }\href
  {https://doi.org/10.1103/PhysRevA.40.4813} {\bibfield  {journal} {\bibinfo
  {journal} {Phys. Rev. A}\ }\textbf {\bibinfo {volume} {40}},\ \bibinfo
  {pages} {4813} (\bibinfo {year} {1989})}\BibitemShut {NoStop}%
\bibitem [{\citenamefont {Kinsler}\ and\ \citenamefont
  {Drummond}(1991)}]{Kinsler1991}%
  \BibitemOpen
  \bibfield  {author} {\bibinfo {author} {\bibfnamefont {P.}~\bibnamefont
  {Kinsler}}\ and\ \bibinfo {author} {\bibfnamefont {P.~D.}\ \bibnamefont
  {Drummond}},\ }\bibfield  {title} {\bibinfo {title} {Quantum dynamics of the
  parametric oscillator},\ }\href {https://doi.org/10.1103/PhysRevA.43.6194}
  {\bibfield  {journal} {\bibinfo  {journal} {Phys. Rev. A}\ }\textbf {\bibinfo
  {volume} {43}},\ \bibinfo {pages} {6194} (\bibinfo {year}
  {1991})}\BibitemShut {NoStop}%
\bibitem [{\citenamefont {Dykman}\ and\ \citenamefont
  {Smelyanski{\u{\i}}}(1988)}]{Dykman1988}%
  \BibitemOpen
  \bibfield  {author} {\bibinfo {author} {\bibfnamefont {M.~I.}\ \bibnamefont
  {Dykman}}\ and\ \bibinfo {author} {\bibfnamefont {V.~N.}\ \bibnamefont
  {Smelyanski{\u{\i}}}},\ }\bibfield  {title} {\bibinfo {title} {Quantum theory
  of transitions between stable states of a nonlinear oscillator interacting
  with a medium in a resonant field},\ }\href@noop {} {\bibfield  {journal}
  {\bibinfo  {journal} {Sov. Phys. JETP}\ }\textbf {\bibinfo {volume} {67}},\
  \bibinfo {pages} {1769} (\bibinfo {year} {1988})},\ \bibinfo {note}
  {{R}ussian original: Zh. Eksp. Teor. Fiz. 94(9), 61 (1988)}\BibitemShut
  {NoStop}%
\bibitem [{\citenamefont {Marthaler}\ and\ \citenamefont
  {Dykman}(2006)}]{Marthaler2006}%
  \BibitemOpen
  \bibfield  {author} {\bibinfo {author} {\bibfnamefont {M.}~\bibnamefont
  {Marthaler}}\ and\ \bibinfo {author} {\bibfnamefont {M.~I.}\ \bibnamefont
  {Dykman}},\ }\bibfield  {title} {\bibinfo {title} {Switching via quantum
  activation: A parametrically modulated oscillator},\ }\href
  {https://doi.org/10.1103/PhysRevA.73.042108} {\bibfield  {journal} {\bibinfo
  {journal} {Phys. Rev. A}\ }\textbf {\bibinfo {volume} {73}},\ \bibinfo
  {pages} {042108} (\bibinfo {year} {2006})}\BibitemShut {NoStop}%
\bibitem [{\citenamefont {Dykman}(2007)}]{Dykman2007}%
  \BibitemOpen
  \bibfield  {author} {\bibinfo {author} {\bibfnamefont {M.~I.}\ \bibnamefont
  {Dykman}},\ }\bibfield  {title} {\bibinfo {title} {Critical exponents in
  metastable decay via quantum activation},\ }\href
  {https://doi.org/10.1103/PhysRevE.75.011101} {\bibfield  {journal} {\bibinfo
  {journal} {Phys. Rev. E}\ }\textbf {\bibinfo {volume} {75}},\ \bibinfo
  {pages} {011101} (\bibinfo {year} {2007})}\BibitemShut {NoStop}%
\bibitem [{\citenamefont {Peano}\ and\ \citenamefont
  {Dykman}(2014)}]{Peano2014}%
  \BibitemOpen
  \bibfield  {author} {\bibinfo {author} {\bibfnamefont {V.}~\bibnamefont
  {Peano}}\ and\ \bibinfo {author} {\bibfnamefont {M.~I.}\ \bibnamefont
  {Dykman}},\ }\bibfield  {title} {\bibinfo {title} {Quantum fluctuations in
  modulated nonlinear oscillators},\ }\href
  {https://doi.org/10.1088/1367-2630/16/1/015011} {\bibfield  {journal}
  {\bibinfo  {journal} {New J. Phys.}\ }\textbf {\bibinfo {volume} {16}},\
  \bibinfo {pages} {015011} (\bibinfo {year} {2014})}\BibitemShut {NoStop}%
\bibitem [{\citenamefont {Guo}\ \emph {et~al.}(2013)\citenamefont {Guo},
  \citenamefont {Peano}, \citenamefont {Marthaler},\ and\ \citenamefont
  {Dykman}}]{Guo2013}%
  \BibitemOpen
  \bibfield  {author} {\bibinfo {author} {\bibfnamefont {L.}~\bibnamefont
  {Guo}}, \bibinfo {author} {\bibfnamefont {V.}~\bibnamefont {Peano}}, \bibinfo
  {author} {\bibfnamefont {M.}~\bibnamefont {Marthaler}},\ and\ \bibinfo
  {author} {\bibfnamefont {M.~I.}\ \bibnamefont {Dykman}},\ }\bibfield  {title}
  {\bibinfo {title} {Quantum critical temperature of a modulated oscillator},\
  }\href {https://doi.org/10.1103/PhysRevA.87.062117} {\bibfield  {journal}
  {\bibinfo  {journal} {Phys. Rev. A}\ }\textbf {\bibinfo {volume} {87}},\
  \bibinfo {pages} {062117} (\bibinfo {year} {2013})}\BibitemShut {NoStop}%
\bibitem [{\citenamefont {Andersen}\ \emph {et~al.}(2020)\citenamefont
  {Andersen}, \citenamefont {Kamal}, \citenamefont {Masluk}, \citenamefont
  {Pop}, \citenamefont {Blais},\ and\ \citenamefont {Devoret}}]{Andersen2020}%
  \BibitemOpen
  \bibfield  {author} {\bibinfo {author} {\bibfnamefont {C.~K.}\ \bibnamefont
  {Andersen}}, \bibinfo {author} {\bibfnamefont {A.}~\bibnamefont {Kamal}},
  \bibinfo {author} {\bibfnamefont {N.~A.}\ \bibnamefont {Masluk}}, \bibinfo
  {author} {\bibfnamefont {I.~M.}\ \bibnamefont {Pop}}, \bibinfo {author}
  {\bibfnamefont {A.}~\bibnamefont {Blais}},\ and\ \bibinfo {author}
  {\bibfnamefont {M.~H.}\ \bibnamefont {Devoret}},\ }\bibfield  {title}
  {\bibinfo {title} {Quantum versus classical switching dynamics of driven
  dissipative {K}err resonators},\ }\href
  {https://doi.org/10.1103/PhysRevApplied.13.044017} {\bibfield  {journal}
  {\bibinfo  {journal} {Phys. Rev. Applied}\ }\textbf {\bibinfo {volume}
  {13}},\ \bibinfo {pages} {044017} (\bibinfo {year} {2020})}\BibitemShut
  {NoStop}%
\bibitem [{\citenamefont {Mylnikov}\ \emph
  {et~al.}(2025{\natexlab{a}})\citenamefont {Mylnikov}, \citenamefont
  {Potashin}, \citenamefont {Ukhtary},\ and\ \citenamefont
  {Sokolovskii}}]{Mylnikov2025a}%
  \BibitemOpen
  \bibfield  {author} {\bibinfo {author} {\bibfnamefont {V.~Y.}\ \bibnamefont
  {Mylnikov}}, \bibinfo {author} {\bibfnamefont {S.~O.}\ \bibnamefont
  {Potashin}}, \bibinfo {author} {\bibfnamefont {M.~S.}\ \bibnamefont
  {Ukhtary}},\ and\ \bibinfo {author} {\bibfnamefont {G.~S.}\ \bibnamefont
  {Sokolovskii}},\ }\href@noop {} {\bibinfo {title} {Switching rates in {K}err
  resonator with two-photon dissipation and driving}} (\bibinfo {year}
  {2025}{\natexlab{a}}),\ \Eprint {https://arxiv.org/abs/2511.13308}
  {arXiv:2511.13308} \BibitemShut {NoStop}%
\bibitem [{\citenamefont {Thompson}\ and\ \citenamefont
  {Kamenev}(2022)}]{Thompson2022}%
  \BibitemOpen
  \bibfield  {author} {\bibinfo {author} {\bibfnamefont {F.}~\bibnamefont
  {Thompson}}\ and\ \bibinfo {author} {\bibfnamefont {A.}~\bibnamefont
  {Kamenev}},\ }\bibfield  {title} {\bibinfo {title} {Qubit decoherence and
  symmetry restoration through real-time instantons},\ }\href
  {https://doi.org/10.1103/PhysRevResearch.4.023020} {\bibfield  {journal}
  {\bibinfo  {journal} {Phys. Rev. Research}\ }\textbf {\bibinfo {volume}
  {4}},\ \bibinfo {pages} {023020} (\bibinfo {year} {2022})}\BibitemShut
  {NoStop}%
\bibitem [{\citenamefont {Thompson}\ and\ \citenamefont
  {Kamenev}(2023)}]{Thompson2023}%
  \BibitemOpen
  \bibfield  {author} {\bibinfo {author} {\bibfnamefont {F.}~\bibnamefont
  {Thompson}}\ and\ \bibinfo {author} {\bibfnamefont {A.}~\bibnamefont
  {Kamenev}},\ }\bibfield  {title} {\bibinfo {title} {Field theory of many-body
  {L}indbladian dynamics},\ }\href {https://doi.org/10.1016/j.aop.2023.169385}
  {\bibfield  {journal} {\bibinfo  {journal} {Ann. Phys.}\ }\textbf {\bibinfo
  {volume} {455}},\ \bibinfo {pages} {169385} (\bibinfo {year} {2023})},\
  \bibinfo {note} {corrigendum: Ann. Phys. 475, 169961 (2025),
  doi:10.1016/j.aop.2025.169961}\BibitemShut {NoStop}%
\bibitem [{\citenamefont {Thompson}\ \emph {et~al.}(2026)\citenamefont
  {Thompson}, \citenamefont {Bone{\ss}}, \citenamefont {Dykman},\ and\
  \citenamefont {Kamenev}}]{Thompson2026}%
  \BibitemOpen
  \bibfield  {author} {\bibinfo {author} {\bibfnamefont {F.}~\bibnamefont
  {Thompson}}, \bibinfo {author} {\bibfnamefont {D.~K.~J.}\ \bibnamefont
  {Bone{\ss}}}, \bibinfo {author} {\bibfnamefont {M.}~\bibnamefont {Dykman}},\
  and\ \bibinfo {author} {\bibfnamefont {A.}~\bibnamefont {Kamenev}},\
  }\bibfield  {title} {\bibinfo {title} {Spectroscopy of quantum phase slips:
  {V}isualizing complex real-time instantons},\ }\href
  {https://doi.org/10.1103/bkyx-wwv1} {\bibfield  {journal} {\bibinfo
  {journal} {Phys. Rev. A}\ }\textbf {\bibinfo {volume} {113}},\ \bibinfo
  {pages} {043712} (\bibinfo {year} {2026})}\BibitemShut {NoStop}%
\bibitem [{\citenamefont {Carde}\ \emph {et~al.}(2026)\citenamefont {Carde},
  \citenamefont {Gautier}, \citenamefont {Didier}, \citenamefont {Petrescu},
  \citenamefont {Cohen},\ and\ \citenamefont {McDonald}}]{Carde2026}%
  \BibitemOpen
  \bibfield  {author} {\bibinfo {author} {\bibfnamefont {L.}~\bibnamefont
  {Carde}}, \bibinfo {author} {\bibfnamefont {R.}~\bibnamefont {Gautier}},
  \bibinfo {author} {\bibfnamefont {N.}~\bibnamefont {Didier}}, \bibinfo
  {author} {\bibfnamefont {A.}~\bibnamefont {Petrescu}}, \bibinfo {author}
  {\bibfnamefont {J.}~\bibnamefont {Cohen}},\ and\ \bibinfo {author}
  {\bibfnamefont {A.}~\bibnamefont {McDonald}},\ }\bibfield  {title} {\bibinfo
  {title} {Nonperturbative switching rates in bistable open quantum systems:
  {F}rom driven {K}err oscillators to dissipative cat qubits},\ }\href
  {https://doi.org/10.1103/q981-pd5j} {\bibfield  {journal} {\bibinfo
  {journal} {Phys. Rev. Lett.}\ }\textbf {\bibinfo {volume} {136}},\ \bibinfo
  {pages} {100402} (\bibinfo {year} {2026})}\BibitemShut {NoStop}%
\bibitem [{\citenamefont {Su}\ \emph {et~al.}(2025)\citenamefont {Su},
  \citenamefont {Corti{\~n}as}, \citenamefont {Venkatraman},\ and\
  \citenamefont {Puri}}]{Su2025}%
  \BibitemOpen
  \bibfield  {author} {\bibinfo {author} {\bibfnamefont {Q.}~\bibnamefont
  {Su}}, \bibinfo {author} {\bibfnamefont {R.~G.}\ \bibnamefont
  {Corti{\~n}as}}, \bibinfo {author} {\bibfnamefont {J.}~\bibnamefont
  {Venkatraman}},\ and\ \bibinfo {author} {\bibfnamefont {S.}~\bibnamefont
  {Puri}},\ }\bibfield  {title} {\bibinfo {title} {Unraveling the switching
  dynamics in a quantum double-well potential},\ }\href
  {https://doi.org/10.1103/dqv5-bvd4} {\bibfield  {journal} {\bibinfo
  {journal} {Phys. Rev. A}\ }\textbf {\bibinfo {volume} {112}},\ \bibinfo
  {pages} {042202} (\bibinfo {year} {2025})}\BibitemShut {NoStop}%
\bibitem [{\citenamefont {Lee}\ \emph {et~al.}(2025)\citenamefont {Lee},
  \citenamefont {Brookes}, \citenamefont {Park}, \citenamefont
  {Szyma{\'n}ska},\ and\ \citenamefont {Ginossar}}]{Lee2025}%
  \BibitemOpen
  \bibfield  {author} {\bibinfo {author} {\bibfnamefont {C.-W.}\ \bibnamefont
  {Lee}}, \bibinfo {author} {\bibfnamefont {P.}~\bibnamefont {Brookes}},
  \bibinfo {author} {\bibfnamefont {K.-S.}\ \bibnamefont {Park}}, \bibinfo
  {author} {\bibfnamefont {M.~H.}\ \bibnamefont {Szyma{\'n}ska}},\ and\
  \bibinfo {author} {\bibfnamefont {E.}~\bibnamefont {Ginossar}},\ }\bibfield
  {title} {\bibinfo {title} {Real-time instanton approach to quantum
  activation},\ }\href {https://doi.org/10.1103/5jtm-ht4n} {\bibfield
  {journal} {\bibinfo  {journal} {Phys. Rev. A}\ }\textbf {\bibinfo {volume}
  {112}},\ \bibinfo {pages} {012216} (\bibinfo {year} {2025})}\BibitemShut
  {NoStop}%
\bibitem [{\citenamefont {Mylnikov}\ \emph
  {et~al.}(2025{\natexlab{b}})\citenamefont {Mylnikov}, \citenamefont
  {Potashin},\ and\ \citenamefont {Kamenev}}]{Mylnikov2025b}%
  \BibitemOpen
  \bibfield  {author} {\bibinfo {author} {\bibfnamefont {V.~Y.}\ \bibnamefont
  {Mylnikov}}, \bibinfo {author} {\bibfnamefont {S.~O.}\ \bibnamefont
  {Potashin}},\ and\ \bibinfo {author} {\bibfnamefont {A.}~\bibnamefont
  {Kamenev}},\ }\href@noop {} {\bibinfo {title} {Qubit decoherence in
  dissipative two-photon resonator: real-time instantons and {W}igner
  function}} (\bibinfo {year} {2025}{\natexlab{b}}),\ \Eprint
  {https://arxiv.org/abs/2512.10921} {arXiv:2512.10921} \BibitemShut {NoStop}%
\bibitem [{\citenamefont {S{\'e}pulcre}(2026)}]{Sepulcre2026}%
  \BibitemOpen
  \bibfield  {author} {\bibinfo {author} {\bibfnamefont {T.}~\bibnamefont
  {S{\'e}pulcre}},\ }\bibfield  {title} {\bibinfo {title} {Analytical phase
  boundary of a quantum driven-dissipative {K}err oscillator from classical
  stochastic instantons},\ }\href {https://doi.org/10.1103/528d-l76d}
  {\bibfield  {journal} {\bibinfo  {journal} {Phys. Rev. Research}\ }\textbf
  {\bibinfo {volume} {8}},\ \bibinfo {pages} {L012058} (\bibinfo {year}
  {2026})}\BibitemShut {NoStop}%
\bibitem [{\citenamefont {Seibold}\ \emph {et~al.}(2025)\citenamefont
  {Seibold}, \citenamefont {Ameye},\ and\ \citenamefont
  {Zilberberg}}]{Seibold2025}%
  \BibitemOpen
  \bibfield  {author} {\bibinfo {author} {\bibfnamefont {K.}~\bibnamefont
  {Seibold}}, \bibinfo {author} {\bibfnamefont {O.}~\bibnamefont {Ameye}},\
  and\ \bibinfo {author} {\bibfnamefont {O.}~\bibnamefont {Zilberberg}},\
  }\bibfield  {title} {\bibinfo {title} {Floquet expansion by counting pump
  photons},\ }\href {https://doi.org/10.1103/PhysRevLett.134.060401} {\bibfield
   {journal} {\bibinfo  {journal} {Phys. Rev. Lett.}\ }\textbf {\bibinfo
  {volume} {134}},\ \bibinfo {pages} {060401} (\bibinfo {year}
  {2025})}\BibitemShut {NoStop}%
\bibitem [{\citenamefont {Ko{\v{s}}ata}\ \emph {et~al.}(2022)\citenamefont
  {Ko{\v{s}}ata}, \citenamefont {Leuch}, \citenamefont {K{\"a}stli},\ and\
  \citenamefont {Zilberberg}}]{Kosata2022}%
  \BibitemOpen
  \bibfield  {author} {\bibinfo {author} {\bibfnamefont {J.}~\bibnamefont
  {Ko{\v{s}}ata}}, \bibinfo {author} {\bibfnamefont {A.}~\bibnamefont {Leuch}},
  \bibinfo {author} {\bibfnamefont {T.}~\bibnamefont {K{\"a}stli}},\ and\
  \bibinfo {author} {\bibfnamefont {O.}~\bibnamefont {Zilberberg}},\ }\bibfield
   {title} {\bibinfo {title} {Fixing the rotating-wave approximation for
  strongly detuned quantum oscillators},\ }\href
  {https://doi.org/10.1103/PhysRevResearch.4.033177} {\bibfield  {journal}
  {\bibinfo  {journal} {Phys. Rev. Research}\ }\textbf {\bibinfo {volume}
  {4}},\ \bibinfo {pages} {033177} (\bibinfo {year} {2022})}\BibitemShut
  {NoStop}%
\bibitem [{\citenamefont {Gardiner}\ and\ \citenamefont
  {Collett}(1985)}]{Gardiner1985}%
  \BibitemOpen
  \bibfield  {author} {\bibinfo {author} {\bibfnamefont {C.~W.}\ \bibnamefont
  {Gardiner}}\ and\ \bibinfo {author} {\bibfnamefont {M.~J.}\ \bibnamefont
  {Collett}},\ }\bibfield  {title} {\bibinfo {title} {Input and output in
  damped quantum systems: Quantum stochastic differential equations and the
  master equation},\ }\href {https://doi.org/10.1103/PhysRevA.31.3761}
  {\bibfield  {journal} {\bibinfo  {journal} {Phys. Rev. A}\ }\textbf {\bibinfo
  {volume} {31}},\ \bibinfo {pages} {3761} (\bibinfo {year}
  {1985})}\BibitemShut {NoStop}%
\bibitem [{\citenamefont {Nowoczyn}\ \emph
  {et~al.}(2026{\natexlab{a}})\citenamefont {Nowoczyn}, \citenamefont
  {Mathey},\ and\ \citenamefont {Seibold}}]{Nowoczyn2026Melting}%
  \BibitemOpen
  \bibfield  {author} {\bibinfo {author} {\bibfnamefont {C.}~\bibnamefont
  {Nowoczyn}}, \bibinfo {author} {\bibfnamefont {L.}~\bibnamefont {Mathey}},\
  and\ \bibinfo {author} {\bibfnamefont {K.}~\bibnamefont {Seibold}},\
  }\bibfield  {title} {\bibinfo {title} {Universal quantum melting of
  quasiperiodic attractors in driven-dissipative cavities},\ }\href
  {https://doi.org/10.1103/pdnh-1yxs} {\bibfield  {journal} {\bibinfo
  {journal} {Phys. Rev. A}\ }\textbf {\bibinfo {volume} {113}},\ \bibinfo
  {pages} {052208} (\bibinfo {year} {2026}{\natexlab{a}})}\BibitemShut
  {NoStop}%
\bibitem [{\citenamefont {Seibold}\ \emph {et~al.}(2020)\citenamefont
  {Seibold}, \citenamefont {Rota},\ and\ \citenamefont
  {Savona}}]{SeiboldRotaSavona2020}%
  \BibitemOpen
  \bibfield  {author} {\bibinfo {author} {\bibfnamefont {K.}~\bibnamefont
  {Seibold}}, \bibinfo {author} {\bibfnamefont {R.}~\bibnamefont {Rota}},\ and\
  \bibinfo {author} {\bibfnamefont {V.}~\bibnamefont {Savona}},\ }\bibfield
  {title} {\bibinfo {title} {Dissipative time crystal in an asymmetric
  nonlinear photonic dimer},\ }\href
  {https://doi.org/10.1103/PhysRevA.101.033839} {\bibfield  {journal} {\bibinfo
   {journal} {Phys. Rev. A}\ }\textbf {\bibinfo {volume} {101}},\ \bibinfo
  {pages} {033839} (\bibinfo {year} {2020})}\BibitemShut {NoStop}%
\bibitem [{\citenamefont {Seibold}(2026)}]{Seibold2026op}%
  \BibitemOpen
  \bibfield  {author} {\bibinfo {author} {\bibfnamefont {K.}~\bibnamefont
  {Seibold}},\ }\href@noop {} {\bibinfo {title} {Preparation geometry and
  slow-sector routing in driven {K}err resonators: an operational spectral
  theory of {L}iouvillians}} (\bibinfo {year} {2026}),\ \Eprint
  {https://arxiv.org/abs/2608.05046} {arXiv:2608.05046 [quant-ph]} \BibitemShut
  {NoStop}%
\bibitem [{\citenamefont {Seibold}\ \emph {et~al.}(2026)\citenamefont
  {Seibold}, \citenamefont {Villa}, \citenamefont {del Pino},\ and\
  \citenamefont {Zilberberg}}]{Seibold2026flow}%
  \BibitemOpen
  \bibfield  {author} {\bibinfo {author} {\bibfnamefont {K.}~\bibnamefont
  {Seibold}}, \bibinfo {author} {\bibfnamefont {G.}~\bibnamefont {Villa}},
  \bibinfo {author} {\bibfnamefont {J.}~\bibnamefont {del Pino}},\ and\
  \bibinfo {author} {\bibfnamefont {O.}~\bibnamefont {Zilberberg}},\ }\bibfield
   {title} {\bibinfo {title} {Manifestations of flow topology in a quantum
  driven-dissipative system},\ }\href {https://doi.org/10.1103/4qh9-j88q}
  {\bibfield  {journal} {\bibinfo  {journal} {Phys. Rev. Research}\ }\textbf
  {\bibinfo {volume} {8}},\ \bibinfo {pages} {023093} (\bibinfo {year}
  {2026})}\BibitemShut {NoStop}%
\bibitem [{\citenamefont {Pawula}(1967)}]{Pawula1967}%
  \BibitemOpen
  \bibfield  {author} {\bibinfo {author} {\bibfnamefont {R.~F.}\ \bibnamefont
  {Pawula}},\ }\bibfield  {title} {\bibinfo {title} {Approximation of the
  linear {B}oltzmann equation by the {F}okker-{P}lanck equation},\ }\href
  {https://doi.org/10.1103/PhysRev.162.186} {\bibfield  {journal} {\bibinfo
  {journal} {Phys. Rev.}\ }\textbf {\bibinfo {volume} {162}},\ \bibinfo {pages}
  {186} (\bibinfo {year} {1967})}\BibitemShut {NoStop}%
\bibitem [{\citenamefont {van Kampen}(2007)}]{VanKampen2007}%
  \BibitemOpen
  \bibfield  {author} {\bibinfo {author} {\bibfnamefont {N.~G.}\ \bibnamefont
  {van Kampen}},\ }\href@noop {} {\emph {\bibinfo {title} {Stochastic Processes
  in Physics and Chemistry}}},\ \bibinfo {edition} {3rd}\ ed.\ (\bibinfo
  {publisher} {Elsevier},\ \bibinfo {address} {Amsterdam},\ \bibinfo {year}
  {2007})\BibitemShut {NoStop}%
\bibitem [{\citenamefont {Gaveau}\ \emph {et~al.}(1997)\citenamefont {Gaveau},
  \citenamefont {Moreau},\ and\ \citenamefont {Toth}}]{Gaveau1997}%
  \BibitemOpen
  \bibfield  {author} {\bibinfo {author} {\bibfnamefont {B.}~\bibnamefont
  {Gaveau}}, \bibinfo {author} {\bibfnamefont {M.}~\bibnamefont {Moreau}},\
  and\ \bibinfo {author} {\bibfnamefont {J.}~\bibnamefont {Toth}},\ }\bibfield
  {title} {\bibinfo {title} {Master equation and {F}okker--{P}lanck equation:
  Comparison of entropy and of rate constants},\ }\href
  {https://doi.org/10.1023/A:1007362811930} {\bibfield  {journal} {\bibinfo
  {journal} {Lett. Math. Phys.}\ }\textbf {\bibinfo {volume} {40}},\ \bibinfo
  {pages} {101} (\bibinfo {year} {1997})}\BibitemShut {NoStop}%
\bibitem [{\citenamefont {Xiang}\ \emph {et~al.}(2026)\citenamefont {Xiang},
  \citenamefont {Li}, \citenamefont {Bai},\ and\ \citenamefont
  {Ma}}]{Xiang2026a}%
  \BibitemOpen
  \bibfield  {author} {\bibinfo {author} {\bibfnamefont {Y.-X.}\ \bibnamefont
  {Xiang}}, \bibinfo {author} {\bibfnamefont {W.}~\bibnamefont {Li}}, \bibinfo
  {author} {\bibfnamefont {Z.}~\bibnamefont {Bai}},\ and\ \bibinfo {author}
  {\bibfnamefont {Y.-Q.}\ \bibnamefont {Ma}},\ }\bibfield  {title} {\bibinfo
  {title} {Switching metastable dynamics in many-body open quantum systems},\
  }\href {https://doi.org/10.1093/nsr/nwag146} {\bibfield  {journal} {\bibinfo
  {journal} {Natl. Sci. Rev.}\ }\textbf {\bibinfo {volume} {13}},\ \bibinfo
  {pages} {nwag146} (\bibinfo {year} {2026})}\BibitemShut {NoStop}%
\bibitem [{\citenamefont {Noachtar}\ and\ \citenamefont
  {Clerk}(2026)}]{Noachtar2026}%
  \BibitemOpen
  \bibfield  {author} {\bibinfo {author} {\bibfnamefont {D.~D.}\ \bibnamefont
  {Noachtar}}\ and\ \bibinfo {author} {\bibfnamefont {A.~A.}\ \bibnamefont
  {Clerk}},\ }\href@noop {} {\bibinfo {title} {Exact metastability in a class
  of driven-dissipative quantum many-body systems}} (\bibinfo {year} {2026}),\
  \Eprint {https://arxiv.org/abs/2606.07736} {arXiv:2606.07736} \BibitemShut
  {NoStop}%
\bibitem [{Sel(2026)}]{SelectionSM}%
  \BibitemOpen
  \href@noop {} {} (\bibinfo {year} {2026}),\ \bibinfo {note} {see Supplemental
  Material for the Wigner generator, stationary-state calculations, activation
  paths, and the analysis of the three-attractor regime.}\BibitemShut {Stop}%
\bibitem [{\citenamefont {Mylnikov}\ and\ \citenamefont
  {Potashin}(2026)}]{Mylnikov2026}%
  \BibitemOpen
  \bibfield  {author} {\bibinfo {author} {\bibfnamefont {V.~Y.}\ \bibnamefont
  {Mylnikov}}\ and\ \bibinfo {author} {\bibfnamefont {S.~O.}\ \bibnamefont
  {Potashin}},\ }\bibfield  {title} {\bibinfo {title} {Large fluctuations in
  open quantum systems},\ }\href {https://doi.org/10.1103/4bgf-ngzg} {\bibfield
   {journal} {\bibinfo  {journal} {Phys. Rev. Research}\ }\textbf {\bibinfo
  {volume} {8}},\ \bibinfo {pages} {043175} (\bibinfo {year}
  {2026})}\BibitemShut {NoStop}%
\bibitem [{\citenamefont {Chan}\ and\ \citenamefont
  {Stambaugh}(2007)}]{Chan2007}%
  \BibitemOpen
  \bibfield  {author} {\bibinfo {author} {\bibfnamefont {H.~B.}\ \bibnamefont
  {Chan}}\ and\ \bibinfo {author} {\bibfnamefont {C.}~\bibnamefont
  {Stambaugh}},\ }\bibfield  {title} {\bibinfo {title} {Activation barrier
  scaling and crossover for noise-induced switching in micromechanical
  parametric oscillators},\ }\href
  {https://doi.org/10.1103/PhysRevLett.99.060601} {\bibfield  {journal}
  {\bibinfo  {journal} {Phys. Rev. Lett.}\ }\textbf {\bibinfo {volume} {99}},\
  \bibinfo {pages} {060601} (\bibinfo {year} {2007})}\BibitemShut {NoStop}%
\bibitem [{\citenamefont {Chan}\ \emph
  {et~al.}(2008{\natexlab{a}})\citenamefont {Chan}, \citenamefont {Dykman},\
  and\ \citenamefont {Stambaugh}}]{Chan2008}%
  \BibitemOpen
  \bibfield  {author} {\bibinfo {author} {\bibfnamefont {H.~B.}\ \bibnamefont
  {Chan}}, \bibinfo {author} {\bibfnamefont {M.~I.}\ \bibnamefont {Dykman}},\
  and\ \bibinfo {author} {\bibfnamefont {C.}~\bibnamefont {Stambaugh}},\
  }\bibfield  {title} {\bibinfo {title} {Paths of fluctuation induced
  switching},\ }\href {https://doi.org/10.1103/PhysRevLett.100.130602}
  {\bibfield  {journal} {\bibinfo  {journal} {Phys. Rev. Lett.}\ }\textbf
  {\bibinfo {volume} {100}},\ \bibinfo {pages} {130602} (\bibinfo {year}
  {2008}{\natexlab{a}})}\BibitemShut {NoStop}%
\bibitem [{\citenamefont {Chan}\ \emph
  {et~al.}(2008{\natexlab{b}})\citenamefont {Chan}, \citenamefont {Dykman},\
  and\ \citenamefont {Stambaugh}}]{Chan2008a}%
  \BibitemOpen
  \bibfield  {author} {\bibinfo {author} {\bibfnamefont {H.~B.}\ \bibnamefont
  {Chan}}, \bibinfo {author} {\bibfnamefont {M.~I.}\ \bibnamefont {Dykman}},\
  and\ \bibinfo {author} {\bibfnamefont {C.}~\bibnamefont {Stambaugh}},\
  }\bibfield  {title} {\bibinfo {title} {Switching-path distribution in
  multidimensional systems},\ }\href
  {https://doi.org/10.1103/PhysRevE.78.051109} {\bibfield  {journal} {\bibinfo
  {journal} {Phys. Rev. E}\ }\textbf {\bibinfo {volume} {78}},\ \bibinfo
  {pages} {051109} (\bibinfo {year} {2008}{\natexlab{b}})}\BibitemShut
  {NoStop}%
\bibitem [{\citenamefont {Bone{\ss}}\ \emph {et~al.}(2026)\citenamefont
  {Bone{\ss}}, \citenamefont {Margiani}, \citenamefont {Belzig}, \citenamefont
  {Eichler},\ and\ \citenamefont {Zilberberg}}]{Boness2026}%
  \BibitemOpen
  \bibfield  {author} {\bibinfo {author} {\bibfnamefont {D.~K.~J.}\
  \bibnamefont {Bone{\ss}}}, \bibinfo {author} {\bibfnamefont {G.}~\bibnamefont
  {Margiani}}, \bibinfo {author} {\bibfnamefont {W.}~\bibnamefont {Belzig}},
  \bibinfo {author} {\bibfnamefont {A.}~\bibnamefont {Eichler}},\ and\ \bibinfo
  {author} {\bibfnamefont {O.}~\bibnamefont {Zilberberg}},\ }\href@noop {}
  {\bibinfo {title} {Nonequilibrium {K}ramers turnover in a {K}err parametric
  oscillator}} (\bibinfo {year} {2026}),\ \Eprint
  {https://arxiv.org/abs/2604.19527} {arXiv:2604.19527} \BibitemShut {NoStop}%
\bibitem [{\citenamefont {Nowoczyn}\ \emph
  {et~al.}(2026{\natexlab{b}})\citenamefont {Nowoczyn}, \citenamefont
  {Mathey},\ and\ \citenamefont {Seibold}}]{Nowoczyn2026Escape}%
  \BibitemOpen
  \bibfield  {author} {\bibinfo {author} {\bibfnamefont {C.}~\bibnamefont
  {Nowoczyn}}, \bibinfo {author} {\bibfnamefont {L.}~\bibnamefont {Mathey}},\
  and\ \bibinfo {author} {\bibfnamefont {K.}~\bibnamefont {Seibold}},\
  }\href@noop {} {\bibinfo {title} {Phase-resolved multichannel quantum escape
  between limit cycles}} (\bibinfo {year} {2026}{\natexlab{b}}),\ \Eprint
  {https://arxiv.org/abs/2605.24122} {arXiv:2605.24122 [quant-ph]} \BibitemShut
  {NoStop}%
\bibitem [{\citenamefont {Noorbala}\ \emph {et~al.}(2018)\citenamefont
  {Noorbala}, \citenamefont {Vennin}, \citenamefont {Assadullahi},
  \citenamefont {Firouzjahi},\ and\ \citenamefont {Wands}}]{Noorbala2018}%
  \BibitemOpen
  \bibfield  {author} {\bibinfo {author} {\bibfnamefont {M.}~\bibnamefont
  {Noorbala}}, \bibinfo {author} {\bibfnamefont {V.}~\bibnamefont {Vennin}},
  \bibinfo {author} {\bibfnamefont {H.}~\bibnamefont {Assadullahi}}, \bibinfo
  {author} {\bibfnamefont {H.}~\bibnamefont {Firouzjahi}},\ and\ \bibinfo
  {author} {\bibfnamefont {D.}~\bibnamefont {Wands}},\ }\bibfield  {title}
  {\bibinfo {title} {Tunneling in stochastic inflation},\ }\href
  {https://doi.org/10.1088/1475-7516/2018/09/032} {\bibfield  {journal}
  {\bibinfo  {journal} {J. Cosmol. Astropart. Phys.}\ }\textbf {\bibinfo
  {volume} {2018}}\bibinfo  {number} { (09)},\ \bibinfo {pages}
  {032}}\BibitemShut {NoStop}%
\bibitem [{\citenamefont {Cohen}\ \emph {et~al.}(2021)\citenamefont {Cohen},
  \citenamefont {Green}, \citenamefont {Premkumar},\ and\ \citenamefont
  {Ridgway}}]{Cohen2021}%
  \BibitemOpen
\bibfield  {number} {  }\bibfield  {author} {\bibinfo {author} {\bibfnamefont
  {T.}~\bibnamefont {Cohen}}, \bibinfo {author} {\bibfnamefont
  {D.}~\bibnamefont {Green}}, \bibinfo {author} {\bibfnamefont
  {A.}~\bibnamefont {Premkumar}},\ and\ \bibinfo {author} {\bibfnamefont
  {A.}~\bibnamefont {Ridgway}},\ }\bibfield  {title} {\bibinfo {title}
  {Stochastic inflation at {NNLO}},\ }\href
  {https://doi.org/10.1007/JHEP09(2021)159} {\bibfield  {journal} {\bibinfo
  {journal} {J. High Energy Phys.}\ }\textbf {\bibinfo {volume} {2021}}\bibinfo
   {number} { (09)},\ \bibinfo {pages} {159}}\BibitemShut {NoStop}%
\bibitem [{\citenamefont {Cohen}\ \emph {et~al.}(2023)\citenamefont {Cohen},
  \citenamefont {Green},\ and\ \citenamefont {Premkumar}}]{Cohen2023}%
  \BibitemOpen
\bibfield  {number} {  }\bibfield  {author} {\bibinfo {author} {\bibfnamefont
  {T.}~\bibnamefont {Cohen}}, \bibinfo {author} {\bibfnamefont
  {D.}~\bibnamefont {Green}},\ and\ \bibinfo {author} {\bibfnamefont
  {A.}~\bibnamefont {Premkumar}},\ }\bibfield  {title} {\bibinfo {title} {Large
  deviations in the early universe},\ }\href
  {https://doi.org/10.1103/PhysRevD.107.083501} {\bibfield  {journal} {\bibinfo
   {journal} {Phys. Rev. D}\ }\textbf {\bibinfo {volume} {107}},\ \bibinfo
  {pages} {083501} (\bibinfo {year} {2023})}\BibitemShut {NoStop}%
\bibitem [{\citenamefont {Green}\ \emph {et~al.}(2026)\citenamefont {Green},
  \citenamefont {Gupta},\ and\ \citenamefont {Premkumar}}]{Green2026}%
  \BibitemOpen
  \bibfield  {author} {\bibinfo {author} {\bibfnamefont {D.}~\bibnamefont
  {Green}}, \bibinfo {author} {\bibfnamefont {K.}~\bibnamefont {Gupta}},\ and\
  \bibinfo {author} {\bibfnamefont {A.}~\bibnamefont {Premkumar}},\ }\href@noop
  {} {\bibinfo {title} {The quantum mechanics of rare events: from quantum
  walks to stochastic inflation}} (\bibinfo {year} {2026}),\ \Eprint
  {https://arxiv.org/abs/2608.06319} {arXiv:2608.06319} \BibitemShut {NoStop}%
\bibitem [{\citenamefont {Hern{\'a}ndez}\ \emph
  {et~al.}(2025{\natexlab{a}})\citenamefont {Hern{\'a}ndez}, \citenamefont
  {Ranard},\ and\ \citenamefont {Riedel}}]{Hernandez2025}%
  \BibitemOpen
  \bibfield  {author} {\bibinfo {author} {\bibfnamefont {F.}~\bibnamefont
  {Hern{\'a}ndez}}, \bibinfo {author} {\bibfnamefont {D.}~\bibnamefont
  {Ranard}},\ and\ \bibinfo {author} {\bibfnamefont {C.~J.}\ \bibnamefont
  {Riedel}},\ }\bibfield  {title} {\bibinfo {title} {Classical correspondence
  beyond the {E}hrenfest time for open quantum systems with general
  {L}indbladians},\ }\href {https://doi.org/10.1007/s00220-024-05146-9}
  {\bibfield  {journal} {\bibinfo  {journal} {Commun. Math. Phys.}\ }\textbf
  {\bibinfo {volume} {406}},\ \bibinfo {pages} {4} (\bibinfo {year}
  {2025}{\natexlab{a}})}\BibitemShut {NoStop}%
\bibitem [{\citenamefont {Hern{\'a}ndez}\ \emph
  {et~al.}(2025{\natexlab{b}})\citenamefont {Hern{\'a}ndez}, \citenamefont
  {Ranard},\ and\ \citenamefont {Riedel}}]{Hernandez2025a}%
  \BibitemOpen
  \bibfield  {author} {\bibinfo {author} {\bibfnamefont {F.}~\bibnamefont
  {Hern{\'a}ndez}}, \bibinfo {author} {\bibfnamefont {D.}~\bibnamefont
  {Ranard}},\ and\ \bibinfo {author} {\bibfnamefont {C.~J.}\ \bibnamefont
  {Riedel}},\ }\href@noop {} {\bibinfo {title} {The threshold for
  quantum-classical correspondence is {$D \sim \hbar^{4/3}$}}} (\bibinfo {year}
  {2025}{\natexlab{b}}),\ \Eprint {https://arxiv.org/abs/2512.17623}
  {arXiv:2512.17623 [quant-ph]} \BibitemShut {NoStop}%
\bibitem [{\citenamefont {Zurek}\ and\ \citenamefont {Paz}(1994)}]{Zurek1994}%
  \BibitemOpen
  \bibfield  {author} {\bibinfo {author} {\bibfnamefont {W.~H.}\ \bibnamefont
  {Zurek}}\ and\ \bibinfo {author} {\bibfnamefont {J.~P.}\ \bibnamefont
  {Paz}},\ }\bibfield  {title} {\bibinfo {title} {Decoherence, chaos, and the
  second law},\ }\href {https://doi.org/10.1103/PhysRevLett.72.2508} {\bibfield
   {journal} {\bibinfo  {journal} {Phys. Rev. Lett.}\ }\textbf {\bibinfo
  {volume} {72}},\ \bibinfo {pages} {2508} (\bibinfo {year}
  {1994})}\BibitemShut {NoStop}%
\bibitem [{\citenamefont {Habib}\ \emph {et~al.}(1998)\citenamefont {Habib},
  \citenamefont {Shizume},\ and\ \citenamefont {Zurek}}]{Habib1998}%
  \BibitemOpen
  \bibfield  {author} {\bibinfo {author} {\bibfnamefont {S.}~\bibnamefont
  {Habib}}, \bibinfo {author} {\bibfnamefont {K.}~\bibnamefont {Shizume}},\
  and\ \bibinfo {author} {\bibfnamefont {W.~H.}\ \bibnamefont {Zurek}},\
  }\bibfield  {title} {\bibinfo {title} {Decoherence, chaos, and the
  correspondence principle},\ }\href
  {https://doi.org/10.1103/PhysRevLett.80.4361} {\bibfield  {journal} {\bibinfo
   {journal} {Phys. Rev. Lett.}\ }\textbf {\bibinfo {volume} {80}},\ \bibinfo
  {pages} {4361} (\bibinfo {year} {1998})}\BibitemShut {NoStop}%
\bibitem [{\citenamefont {Pattanayak}\ \emph {et~al.}(2003)\citenamefont
  {Pattanayak}, \citenamefont {Sundaram},\ and\ \citenamefont
  {Greenbaum}}]{Pattanayak2003}%
  \BibitemOpen
  \bibfield  {author} {\bibinfo {author} {\bibfnamefont {A.~K.}\ \bibnamefont
  {Pattanayak}}, \bibinfo {author} {\bibfnamefont {B.}~\bibnamefont
  {Sundaram}},\ and\ \bibinfo {author} {\bibfnamefont {B.~D.}\ \bibnamefont
  {Greenbaum}},\ }\bibfield  {title} {\bibinfo {title} {Parameter scaling in
  the decoherent quantum-classical transition for chaotic systems},\ }\href
  {https://doi.org/10.1103/PhysRevLett.90.014103} {\bibfield  {journal}
  {\bibinfo  {journal} {Phys. Rev. Lett.}\ }\textbf {\bibinfo {volume} {90}},\
  \bibinfo {pages} {014103} (\bibinfo {year} {2003})}\BibitemShut {NoStop}%
\bibitem [{\citenamefont {Gammal}\ and\ \citenamefont
  {Pattanayak}(2007)}]{Gammal2007}%
  \BibitemOpen
  \bibfield  {author} {\bibinfo {author} {\bibfnamefont {A.}~\bibnamefont
  {Gammal}}\ and\ \bibinfo {author} {\bibfnamefont {A.~K.}\ \bibnamefont
  {Pattanayak}},\ }\bibfield  {title} {\bibinfo {title} {Quantum entropy
  dynamics for chaotic systems beyond the classical limit},\ }\href
  {https://doi.org/10.1103/PhysRevE.75.036221} {\bibfield  {journal} {\bibinfo
  {journal} {Phys. Rev. E}\ }\textbf {\bibinfo {volume} {75}},\ \bibinfo
  {pages} {036221} (\bibinfo {year} {2007})}\BibitemShut {NoStop}%
\bibitem [{\citenamefont {Galkowski}\ \emph {et~al.}(2025)\citenamefont
  {Galkowski}, \citenamefont {Zworski},\ and\ \citenamefont
  {Huang}}]{Galkowski2025}%
  \BibitemOpen
  \bibfield  {author} {\bibinfo {author} {\bibfnamefont {J.}~\bibnamefont
  {Galkowski}}, \bibinfo {author} {\bibfnamefont {M.}~\bibnamefont {Zworski}},\
  and\ \bibinfo {author} {\bibfnamefont {Z.}~\bibnamefont {Huang}},\ }\bibfield
   {title} {\bibinfo {title} {Classical--quantum correspondence in {L}indblad
  evolution},\ }\href {https://doi.org/10.1063/5.0224648} {\bibfield  {journal}
  {\bibinfo  {journal} {J. Math. Phys.}\ }\textbf {\bibinfo {volume} {66}},\
  \bibinfo {pages} {091503} (\bibinfo {year} {2025})}\BibitemShut {NoStop}%
\bibitem [{\citenamefont {Li}(2026{\natexlab{a}})}]{Li2026}%
  \BibitemOpen
  \bibfield  {author} {\bibinfo {author} {\bibfnamefont {Z.}~\bibnamefont
  {Li}},\ }\bibfield  {title} {\bibinfo {title} {Long-time quantum--classical
  correspondence for open systems in trace norm},\ }\href
  {https://doi.org/10.1007/s00023-025-01613-8} {\bibfield  {journal} {\bibinfo
  {journal} {Ann. Henri Poincar{\'e}}\ }\textbf {\bibinfo {volume} {27}},\
  \bibinfo {pages} {3113} (\bibinfo {year} {2026}{\natexlab{a}})}\BibitemShut
  {NoStop}%
\bibitem [{\citenamefont {Wagner}\ \emph {et~al.}(2026)\citenamefont {Wagner},
  \citenamefont {Maki}, \citenamefont {Zilberberg},\ and\ \citenamefont
  {Seibold}}]{Wagner2026}%
  \BibitemOpen
  \bibfield  {author} {\bibinfo {author} {\bibfnamefont {J.}~\bibnamefont
  {Wagner}}, \bibinfo {author} {\bibfnamefont {J.}~\bibnamefont {Maki}},
  \bibinfo {author} {\bibfnamefont {O.}~\bibnamefont {Zilberberg}},\ and\
  \bibinfo {author} {\bibfnamefont {K.}~\bibnamefont {Seibold}},\ }\href@noop
  {} {\bibinfo {title} {Generalized master equation for driven quantum
  oscillators: microscopic origin of nonlinear dissipation and asymmetric
  resonances}} (\bibinfo {year} {2026}),\ \Eprint
  {https://arxiv.org/abs/2605.08021} {arXiv:2605.08021 [quant-ph]} \BibitemShut
  {NoStop}%
\bibitem [{\citenamefont {Venkatraman}\ \emph {et~al.}(2024)\citenamefont
  {Venkatraman}, \citenamefont {Xiao}, \citenamefont {Corti{\~n}as},\ and\
  \citenamefont {Devoret}}]{Venkatraman2024}%
  \BibitemOpen
  \bibfield  {author} {\bibinfo {author} {\bibfnamefont {J.}~\bibnamefont
  {Venkatraman}}, \bibinfo {author} {\bibfnamefont {X.}~\bibnamefont {Xiao}},
  \bibinfo {author} {\bibfnamefont {R.~G.}\ \bibnamefont {Corti{\~n}as}},\ and\
  \bibinfo {author} {\bibfnamefont {M.~H.}\ \bibnamefont {Devoret}},\
  }\bibfield  {title} {\bibinfo {title} {Nonlinear dissipation in a driven
  superconducting circuit},\ }\href
  {https://doi.org/10.1103/PhysRevA.110.042411} {\bibfield  {journal} {\bibinfo
   {journal} {Phys. Rev. A}\ }\textbf {\bibinfo {volume} {110}},\ \bibinfo
  {pages} {042411} (\bibinfo {year} {2024})}\BibitemShut {NoStop}%
\bibitem [{\citenamefont {Roberts}\ \emph {et~al.}(2021)\citenamefont
  {Roberts}, \citenamefont {Lingenfelter},\ and\ \citenamefont
  {Clerk}}]{Roberts2021}%
  \BibitemOpen
  \bibfield  {author} {\bibinfo {author} {\bibfnamefont {D.}~\bibnamefont
  {Roberts}}, \bibinfo {author} {\bibfnamefont {A.}~\bibnamefont
  {Lingenfelter}},\ and\ \bibinfo {author} {\bibfnamefont {A.~A.}\ \bibnamefont
  {Clerk}},\ }\bibfield  {title} {\bibinfo {title} {Hidden time-reversal
  symmetry, quantum detailed balance and exact solutions of driven-dissipative
  quantum systems},\ }\href {https://doi.org/10.1103/PRXQuantum.2.020336}
  {\bibfield  {journal} {\bibinfo  {journal} {PRX Quantum}\ }\textbf {\bibinfo
  {volume} {2}},\ \bibinfo {pages} {020336} (\bibinfo {year}
  {2021})}\BibitemShut {NoStop}%
\bibitem [{\citenamefont {Roberts}\ and\ \citenamefont
  {Clerk}(2020)}]{Roberts2020}%
  \BibitemOpen
  \bibfield  {author} {\bibinfo {author} {\bibfnamefont {D.}~\bibnamefont
  {Roberts}}\ and\ \bibinfo {author} {\bibfnamefont {A.~A.}\ \bibnamefont
  {Clerk}},\ }\bibfield  {title} {\bibinfo {title} {Driven-dissipative quantum
  {K}err resonators: New exact solutions, photon blockade and quantum
  bistability},\ }\href {https://doi.org/10.1103/PhysRevX.10.021022} {\bibfield
   {journal} {\bibinfo  {journal} {Phys. Rev. X}\ }\textbf {\bibinfo {volume}
  {10}},\ \bibinfo {pages} {021022} (\bibinfo {year} {2020})}\BibitemShut
  {NoStop}%
\bibitem [{\citenamefont {Grimm}\ \emph {et~al.}(2020)\citenamefont {Grimm},
  \citenamefont {Frattini}, \citenamefont {Puri}, \citenamefont {Mundhada},
  \citenamefont {Touzard}, \citenamefont {Mirrahimi}, \citenamefont {Girvin},
  \citenamefont {Shankar},\ and\ \citenamefont {Devoret}}]{Grimm2020}%
  \BibitemOpen
  \bibfield  {author} {\bibinfo {author} {\bibfnamefont {A.}~\bibnamefont
  {Grimm}}, \bibinfo {author} {\bibfnamefont {N.~E.}\ \bibnamefont {Frattini}},
  \bibinfo {author} {\bibfnamefont {S.}~\bibnamefont {Puri}}, \bibinfo {author}
  {\bibfnamefont {S.~O.}\ \bibnamefont {Mundhada}}, \bibinfo {author}
  {\bibfnamefont {S.}~\bibnamefont {Touzard}}, \bibinfo {author} {\bibfnamefont
  {M.}~\bibnamefont {Mirrahimi}}, \bibinfo {author} {\bibfnamefont {S.~M.}\
  \bibnamefont {Girvin}}, \bibinfo {author} {\bibfnamefont {S.}~\bibnamefont
  {Shankar}},\ and\ \bibinfo {author} {\bibfnamefont {M.~H.}\ \bibnamefont
  {Devoret}},\ }\bibfield  {title} {\bibinfo {title} {Stabilization and
  operation of a {K}err-cat qubit},\ }\href
  {https://doi.org/10.1038/s41586-020-2587-z} {\bibfield  {journal} {\bibinfo
  {journal} {Nature}\ }\textbf {\bibinfo {volume} {584}},\ \bibinfo {pages}
  {205} (\bibinfo {year} {2020})}\BibitemShut {NoStop}%
\bibitem [{\citenamefont {Scigliuzzo}\ \emph {et~al.}(2020)\citenamefont
  {Scigliuzzo}, \citenamefont {Bengtsson}, \citenamefont {Besse}, \citenamefont
  {Wallraff}, \citenamefont {Delsing},\ and\ \citenamefont
  {Gasparinetti}}]{Scigliuzzo2020}%
  \BibitemOpen
  \bibfield  {author} {\bibinfo {author} {\bibfnamefont {M.}~\bibnamefont
  {Scigliuzzo}}, \bibinfo {author} {\bibfnamefont {A.}~\bibnamefont
  {Bengtsson}}, \bibinfo {author} {\bibfnamefont {J.-C.}\ \bibnamefont
  {Besse}}, \bibinfo {author} {\bibfnamefont {A.}~\bibnamefont {Wallraff}},
  \bibinfo {author} {\bibfnamefont {P.}~\bibnamefont {Delsing}},\ and\ \bibinfo
  {author} {\bibfnamefont {S.}~\bibnamefont {Gasparinetti}},\ }\bibfield
  {title} {\bibinfo {title} {Primary thermometry of propagating microwaves in
  the quantum regime},\ }\href {https://doi.org/10.1103/PhysRevX.10.041054}
  {\bibfield  {journal} {\bibinfo  {journal} {Phys. Rev. X}\ }\textbf {\bibinfo
  {volume} {10}},\ \bibinfo {pages} {041054} (\bibinfo {year}
  {2020})}\BibitemShut {NoStop}%
\bibitem [{\citenamefont {Sivak}\ \emph {et~al.}(2019)\citenamefont {Sivak},
  \citenamefont {Frattini}, \citenamefont {Joshi}, \citenamefont
  {Lingenfelter}, \citenamefont {Shankar},\ and\ \citenamefont
  {Devoret}}]{Sivak2019}%
  \BibitemOpen
  \bibfield  {author} {\bibinfo {author} {\bibfnamefont {V.~V.}\ \bibnamefont
  {Sivak}}, \bibinfo {author} {\bibfnamefont {N.~E.}\ \bibnamefont {Frattini}},
  \bibinfo {author} {\bibfnamefont {V.~R.}\ \bibnamefont {Joshi}}, \bibinfo
  {author} {\bibfnamefont {A.}~\bibnamefont {Lingenfelter}}, \bibinfo {author}
  {\bibfnamefont {S.}~\bibnamefont {Shankar}},\ and\ \bibinfo {author}
  {\bibfnamefont {M.~H.}\ \bibnamefont {Devoret}},\ }\bibfield  {title}
  {\bibinfo {title} {Kerr-free three-wave mixing in superconducting quantum
  circuits},\ }\href {https://doi.org/10.1103/PhysRevApplied.11.054060}
  {\bibfield  {journal} {\bibinfo  {journal} {Phys. Rev. Applied}\ }\textbf
  {\bibinfo {volume} {11}},\ \bibinfo {pages} {054060} (\bibinfo {year}
  {2019})}\BibitemShut {NoStop}%
\bibitem [{\citenamefont {Starobinsky}(1986)}]{Starobinsky1986}%
  \BibitemOpen
  \bibfield  {author} {\bibinfo {author} {\bibfnamefont {A.~A.}\ \bibnamefont
  {Starobinsky}},\ }\bibfield  {title} {\bibinfo {title} {Stochastic de
  {S}itter (inflationary) stage in the early universe},\ }in\ \href
  {https://doi.org/10.1007/3-540-16452-9_6} {\emph {\bibinfo {booktitle} {Field
  Theory, Quantum Gravity and Strings}}},\ \bibinfo {series} {Lecture Notes in
  Physics}, Vol.\ \bibinfo {volume} {246},\ \bibinfo {editor} {edited by\
  \bibinfo {editor} {\bibfnamefont {H.~J.}\ \bibnamefont {de~Vega}}\ and\
  \bibinfo {editor} {\bibfnamefont {N.}~\bibnamefont {S{\'a}nchez}}}\ (\bibinfo
   {publisher} {Springer},\ \bibinfo {year} {1986})\ pp.\ \bibinfo {pages}
  {107--126}\BibitemShut {NoStop}%
\bibitem [{\citenamefont {Li}(2026{\natexlab{b}})}]{Li2026a}%
  \BibitemOpen
  \bibfield  {author} {\bibinfo {author} {\bibfnamefont {Y.-Z.}\ \bibnamefont
  {Li}},\ }\bibfield  {title} {\bibinfo {title} {Stochastic inflation as an
  open quantum system},\ }\href {https://doi.org/10.1103/hlfz-8lhg} {\bibfield
  {journal} {\bibinfo  {journal} {Phys. Rev. Lett.}\ }\textbf {\bibinfo
  {volume} {136}},\ \bibinfo {pages} {071501} (\bibinfo {year}
  {2026}{\natexlab{b}})}\BibitemShut {NoStop}%
\bibitem [{\citenamefont {Christie}\ \emph {et~al.}(2026)\citenamefont
  {Christie}, \citenamefont {Joo}, \citenamefont {Kaplanek}, \citenamefont
  {Vennin},\ and\ \citenamefont {Wands}}]{Christie2026}%
  \BibitemOpen
  \bibfield  {author} {\bibinfo {author} {\bibfnamefont {R.}~\bibnamefont
  {Christie}}, \bibinfo {author} {\bibfnamefont {J.}~\bibnamefont {Joo}},
  \bibinfo {author} {\bibfnamefont {G.}~\bibnamefont {Kaplanek}}, \bibinfo
  {author} {\bibfnamefont {V.}~\bibnamefont {Vennin}},\ and\ \bibinfo {author}
  {\bibfnamefont {D.}~\bibnamefont {Wands}},\ }\href@noop {} {\bibinfo {title}
  {Quantum stochastic inflation}} (\bibinfo {year} {2026}),\ \Eprint
  {https://arxiv.org/abs/2606.12636} {arXiv:2606.12636} \BibitemShut {NoStop}%
\end{thebibliography}%

\clearpage
\section*{End Matter}

\textit{Relation to finite-time correspondence}---Hernández, Ranard and Riedel bound the distance between the states evolved by a Lindblad
master equation with $[\hat x,\hat p]=i\hbar$ and its Fokker--Planck counterpart of diffusion $D$ by $t\,\hbar^2D^{-3/2}$,
which vanishes at fixed $t$ for $D\gg\hbar^{4/3}$, a threshold attained in an explicit example~\cite{Hernandez2025,Hernandez2025a,Zurek1994,Habib1998,Pattanayak2003,Gammal2007,Galkowski2025,Li2026}. With $\hbar\to\heff$ and
$D=\kappa\epsilon/2$ this reads $\epsilon\gg\heff^{4/3}$, which holds along our scaling, since
$\epsilon\ge\heff$. For the noise strength the thresholds are ordered as $\heff^{4/3}\ll\heff\ll\heff^{2/3}$: finite-time
dynamics, escape actions, stationary log ratio. The quartic Kerr symbol violates the
bounded-derivative assumption of the theorem, the bound grows linearly in $t$ while selection is decided on the
switching time $\exp(S/\epsilon)$, and activated escape produces derivatives of order $\epsilon^{-1}$. Uniform-in-time bounds are
open~\cite{Hernandez2025}. Our family illustrates that correspondence of local observables need not extend to stationary
weights (Table~\ref{tab:regimes}).

\textit{Truncated Wigner approximation in physical parameters}---With $\epsilon=\heff(1+2n_{\rm th})$ and
$\zeta=(1+2n_{\rm th})^{-2}$, the leading term of Eq.~\eqref{eq:crossover} becomes, for $\zeta\ll1$ ($n_{\rm th}\gg1$),
$\Delta\ell\simeq\Delta B/[\heff(1+2n_{\rm th})^3]$, so the TWA log ratio is accurate only
for $\heff(1+2n_{\rm th})^3\gg1$. With $\epsilon\to0$, $n_{\rm th}$ must then lie in the window $\heff^{-1/3}\ll n_{\rm
th}\ll\heff^{-1}$. At fixed $n_{\rm th}$ the full shift $[R_\infty(\zeta)-R_\infty(0)]/\epsilon$ grows as $1/\heff$. In
vacuum, up to prefactors, the TWA overestimates $k_{L\to H}$ by $e^{0.0276/\epsilon}$ and underestimates $k_{H\to L}$ by
$e^{0.0061/\epsilon}$, about $7.5\times10^2$ and $4.3$ at $\epsilon=1/240$. 

\textit{General nonlinear Hamiltonians}---For linear jump operators and a scaled Weyl symbol $h(\bm x)=\heff H_W(\bm x)$ that is independent of $\heff$ and analytic near the escape paths, the Moyal
term of order $2k+1$ carries the weight $\heff^{2k}$. On the escape paths it is of order $\zeta^k/\epsilon$, like the drift.
Where the Moyal series converges, it sums to $(2/\sqrt\zeta)\,{\rm Im}[h(\bm x+i\sqrt\zeta J^{\rm T}\bm\pi/2)]$, with $J^{\rm T}\bm\pi=(-\pi_P,\pi_X)$, which replaces
the Hamiltonian flow term and the cubic term $H_3$ of Eq.~\eqref{eq:eikonal} and reduces to them for the Kerr symbol. At fixed $\zeta$ each nonvanishing Moyal
term can contribute to the actions, $S_a=S_a(0)+\zeta B_a+\zeta^2C_a+\dots$, and only $H_3$ enters $B_a$. On the path $\heff=c\,\epsilon^{3/2}$
the order-$\zeta^k$ term of the log ratio scales as $c^{2k}\epsilon^{k-1}$, so only $k=1$ gives a nonvanishing limit: $\heff\ll\epsilon^{3/2}$
holds for any such nonlinearity with smooth branches and $B_H\neq B_L$. If the action difference changes first
at order $\zeta^r$, the threshold becomes $\heff\ll\epsilon^{1+1/(2r)}$. An exact exchange symmetry keeps it zero at
all orders (SM, Sec.~S9).

\textit{Scope of the master equation}---Equation~\eqref{eq:master} describes a broadband Markovian reservoir with
linear jump operators~\cite{Gardiner1985}, and Eq.~\eqref{eq:wigner} is exact for it. Microscopic reductions of driven
nonlinear resonators can add nonlinear and drive-dependent dissipation even for bilinear system--bath
coupling~\cite{Wagner2026,Venkatraman2024}, and Kerr experiments show weak two-photon loss~\cite{Beaulieu2025}.
Two-photon loss $\heff\widetilde\kappa_2\mathcal D[\hat a^2]$ adds nonlinear damping, state-dependent diffusion and the
term $-\zeta\widetilde\kappa_2(\bm x\cdot\bm\pi)|\bm\pi|^2/8$ to $H_\zeta$ (SM, Sec.~S10). Matching $\epsilon$ then no
longer equates the TWA generators, but a resonator compared with its own TWA keeps the threshold
$\heff\ll\epsilon^{3/2}$ under the assumptions of Eq.~\eqref{eq:crossover}. An error $\delta R$ of the effective model in
$S_H-S_L$ shifts $\ell$ by $\delta R/\epsilon$, up to prefactors. The selected attractor changes only if $\delta R$
opposes $R_\infty$ and exceeds $|R_\infty|\simeq0.013$--$0.016$ at the reference point.

\textit{Hidden time-reversal symmetry}---The vacuum resonator has the hidden time-reversal symmetry of Ref.~\cite{Roberts2021}, which permits an exact
coherent-quantum-absorber construction of its stationary state~\cite{Roberts2020,Roberts2021}. Thermal noise breaks it. The shift $\bm y=\bm x-\sqrt\zeta\,\bm\pi/2$ preserves the actions and removes $\zeta H_3$ for every $\zeta$, leaving a
state-dependent diffusion tensor that can be indefinite, so the transformed problem is in general no classical diffusion. Only at $\zeta=1$ does the transformed problem satisfy a zero-current potential condition, which gives both actions
in closed form~\cite{Carde2026}, $S_L=0.0761412$ and $S_H=0.0601493$. The TWA violates this condition (its drift has curl
$2\Delta-4I$), and so does the thermal partner (SM, Sec.~S11): the quantum actions follow analytically
but differ from those of the TWA. The correlation test
$\langle\hat a^2(t)\hat a(0)\rangle=\langle\hat a(t)\hat a^2(0)\rangle$ holds to $10^{-13}$ in vacuum and fails for
the thermal partner (SM, Sec.~S11).

\textit{Linear response}---The stationary linear response $\epsilon\partial_\zeta\ell|_{\zeta=0}$ to $\mathcal L_3$ at the TWA point
gives the slope of Eq.~\eqref{eq:crossover} independently. At the reference point it
reaches $-0.0170$ at $1/\epsilon=400$ and extrapolates linearly in $\epsilon$ to
$-0.0176$, against $\Delta B=-0.0180$. At the TWA equal-action root
$\Ft_c(0)$ it reaches $-0.0167$ at $1/\epsilon=320$, against $\Delta B_*=-0.01772$. In the mode
factorization of Ref.~\cite{Seibold2026op}, the slow mode accounts for $100$--$103\%$ of it and the faster modes
contribute with opposite sign (SM, Sec.~S7).

\textit{Experimental access}---Superconducting Kerr resonators resolve metastable states, switching and the Liouvillian
gap~\cite{Andersen2020,Grimm2020,Frattini2024,Beaulieu2025}. The thermal partner of Table~\ref{tab:pair}
can in principle be realized with $n_{\rm th}=1/2$ from calibrated injected noise~\cite{Scigliuzzo2020}, $U$ halved in
situ~\cite{Sivak2019} and $F$ raised by $\sqrt2$, with $\Delta$ and $\kappa$ recalibrated to keep the common drift and diffusion. Stationary weights and the slow relaxation rate give $k_{L\to H}=\Gamma\pi_H$ and
$k_{H\to L}=\Gamma\pi_L$~\cite{Seibold2026op}. In vacuum, $1/\Gamma$ grows from $10^2/\kappa$ at $1/\epsilon=60$ to
$2\times10^7/\kappa$ at $1/\epsilon=240$ ($0.16\,$ms to $30\,$s for $\kappa/2\pi=100\,$kHz).

\textit{Stochastic inflation}---The coarse-grained inflaton $\phi$ obeys a Fokker--Planck equation with drift
$-V'(\phi)/3H$ and diffusion $H^3/8\pi^2$~\cite{Starobinsky1986}, the Wigner equation of a master equation for long-wavelength
modes~\cite{Li2026a,Christie2026}. At next-to-next-to-leading order a third-derivative term
appears~\cite{Cohen2021}. First-passage probabilities~\cite{Noorbala2018} are one input to the final populations of the vacua. For exits $A$ and $B$ from a metastable minimum, shifts $\delta S_a\to0$ of the exit actions
change $\ln(k_A/k_B)$ by $(\delta S_B-\delta S_A)/\epsilon$.

\end{document}